\documentclass[12pt]{article}

\usepackage{newtxtext,newtxmath}
\usepackage{graphicx}

\usepackage[letterpaper,margin=1in]{geometry}

\renewenvironment{abstract}
	{\quotation}
	{\endquotation}

\date{}

\makeatletter
\renewcommand{\fnum@figure}{\textbf{Figure \thefigure}}
\renewcommand{\fnum@table}{\textbf{Table \thetable}}
\makeatother

\usepackage{scicite}

\usepackage{url}
\usepackage{booktabs,longtable}
\usepackage{float}
\usepackage{ragged2e}
\usepackage{tikz}
\usetikzlibrary{arrows.meta, positioning, shapes.geometric}

\def\scititle{
	Expanding public health insurance in childhood reduces epigenetic age acceleration
}
\title{\bfseries \boldmath \scititle}

\author{
	Nicolau~Martin-Bassols$^{1\S}$,
	Lauren~Schmitz$^{2\S}$,
	Elisabetta~De~Cao$^{3\ast}$,
	Pietro~Biroli$^{3\dagger}$\and
	\small$^{1}$University of Southern California, Los Angeles, CA, USA.\and
	\small$^{2}$University of Wisconsin--Madison, Madison, WI, USA.\and
	\small$^{3}$University of Bologna, Bologna, Italy.\and
	\small$^\ast$Corresponding author. Email: elisabetta.decao@unibo.it\and
	\small$^\S$Shared first author. $^\dagger$Last author.
}

\begin{document} 

% Insert the title and author list
\maketitle

% Abstract, in bold
\begin{abstract} \bfseries \boldmath
Early-life conditions shape lifelong health, yet their biological consequences may remain latent for decades, limiting the evaluation of childhood policies. Epigenetic clocks, DNA methylation biomarkers predictive of morbidity and mortality, may help overcome this limitation. Using a simulated-instrument design, we link children in the Future of Families and Child Wellbeing Study to expansions in public health insurance eligibility (Medicaid and the Children’s Health Insurance Program). An additional wave of eligibility reduced PCGrimAge epigenetic age acceleration by 0.07 standard deviations at ages 9 and 15, partly via decreased smoking exposure. These results provide causal evidence that social policies implemented at population scale can leave measurable molecular signatures in childhood, long before disease emerges.
\end{abstract}

% The first paragraph of any Science paper does NOT have a heading
% Nor is it indented
\noindent
Early life is a period of rapid biological development, when environmental exposures can shape physiology years or decades before disease emerges \cite{barker1990fetal,perera2020role,mitchell2016dna}. Social policies that change children's early environments may therefore affect long-run health through biological pathways that only become clinically visible at older ages. One of the largest policies that affect children in the United States is public health insurance coverage for children in low- and moderate-income households. Enrollment in Medicaid and the Children's Health Insurance Program (CHIP) has increased dramatically since the 1980s; in 2025, approximately 37 million children, or roughly half of all children in the U.S., were enrolled \cite{CMS}.

Childhood coverage increases access to care and reduces avoidable hospitalizations, disability, and mortality \cite{howell2012impact, bermudez2005relationship, aizer2007public, kaestner2001medicaid, szilagyi2006improved}. Yet evidence that it improves children's underlying health is mixed and limited \cite{howell2012impact}. Children are generally healthy, conventional health indicators show limited variation, and changes in chronic-disease risk can take decades to become clinically visible \cite{moffitt2017longitudinal}. Therefore, a policy could alter the biological conditions of development without producing immediate differences in diagnoses, body size, or self-reported health. If those changes accumulate into later inequalities in morbidity and mortality, conventional evaluations will miss part of the policy's effect precisely when prevention is most valuable. This creates a persistent challenge for policy evaluation: programs to promote healthy development cannot be easily assessed or improved when their health effects take years or decades to observe \cite{scorza2026epigenetic}. 

Detecting the early health effects of policy interventions therefore requires a measure that varies among healthy children, responds to their social environments, and predicts disease before it emerges. Epigenetic clocks, a recent advance in molecular aging research, meet these criteria. They are algorithms that use DNA methylation (DNAm) data, a chemical modification that regulates gene accessibility and changes with both genes and environment, to estimate biological age or pace of aging \cite{horvath2018dna}. Epigenetic aging measures are among the strongest predictors of later-life morbidity and mortality \cite{horvath2018dna, oblak2021systematic, moqri2023biomarkers}, and because DNAm changes precede clinical disease, they are increasingly used as surrogate endpoints in intervention research \cite{waziry2023effect, sehgal2024dnam, perri2025expert}. Although most clocks were developed in adults, evidence suggests that clocks trained on adult markers of aging and mortality are also informative in children \cite{willems2026social, raffington2021socioeconomic}, consistent with the idea that environmental exposures during critical prenatal and early childhood periods leave durable molecular imprints \cite{barker1990fetal, perera2020role, mitchell2016dna}. Early-life disadvantage is associated with faster epigenetic aging decades later in adulthood \cite{schmitz2023associations, schmitz2022socioeconomic, willems2026social}. These signatures are already detectable in childhood, where faster epigenetic aging is associated with socioeconomic disadvantage \cite{willems2026social,taddess2026early} and with body mass index, height, pubertal timing, and mental health \cite{raffington2024associations, raffington2021socioeconomic, taddess2026early}, early markers of risk profiles that precede chronic disease in adulthood. These associations suggest that epigenetic clocks capture the biological embedding of social conditions years before disease emerges.

However, causal evidence that social conditions can shift these biomarkers remains scarce. In utero exposures to historical shocks or famine have been linked to accelerated epigenetic aging and pace of aging later in life \cite{schmitz2022utero,cheng2024accelerated}, and one randomized trial found that postnatal cash transfers to low-income families slowed children's pace of aging at age 4 \cite{raffington2026Effects}. These studies establish that rare early-life shocks and targeted experimental interventions can causally affect epigenetic aging, raising the question of whether large-scale public policy can alter biological aging across a population is unknown. This is the question we address. 

We use a natural experiment created by the 1997 introduction of CHIP and subsequent expansions of Medicaid and CHIP, which extended coverage to children in families with income too high for traditional Medicaid but too low to afford private insurance. Because states set their own income thresholds and expanded eligibility on different timelines, otherwise similar children born in different states and years faced different probabilities of public insurance eligibility in early life. We isolate this policy-driven variation using simulated eligibility, a standard instrument in the Medicaid literature \cite{currie1996health, currie1996saving, brown2020long, east2023multigenerational}, and link it to DNAm measured at ages 9 and 15 in the Future of Families and Child Wellbeing Study (FFCWS), a birth cohort whose baseline coincides with the CHIP rollout and that oversampled low-income urban families likely to be affected by expansions \cite{reichman2001fragile}. We focus on two clocks most consistently linked to social exposures in both children and adults \cite{schmitz2022socioeconomic, willems2026social}: PCGrimAge, a principal-components version \cite{higgins2022pcclocks} of a strong mortality predictor \cite{lu2019grimage, lu2022dna}, and DunedinPACE, which estimates the pace of aging from longitudinal change in clinical biomarkers \cite{belsky2022dunedinpace}. We find that an additional wave of Medicaid/CHIP eligibility reduced PCGrimAge epigenetic age acceleration by 0.069 SD at age 9 ($p = 0.005$) and 0.068 SD at age 15 ($p = 0.031$), with no detectable effect on DunedinPACE. These results show that public policy can alter biological aging signatures well before most chronic diseases become clinically apparent.

\subsection*{A natural experiment in children's health insurance policy} 

Medicaid and CHIP eligibility varied substantially across states, years, and child ages (Fig.~\ref{fig:maps_eligibility}a). In 1998, several Mountain West and Plains states (e.g., Montana, Wyoming, and the Dakotas) capped eligibility at or below 150\% of the federal poverty line, whereas several Midwestern and Northeastern states (e.g., Minnesota, Missouri, Vermont, and Rhode Island) extended coverage to 250--350\%. By 2018, thresholds were higher in most states, but substantial heterogeneity remained. 

We isolated the policy-driven component of this variation using simulated eligibility, a standard instrument in the Medicaid literature \cite{currie1996health, currie1996saving, brown2020long, east2023multigenerational}. For each state-year-age cell, we applied that state's Medicaid and CHIP rules to a fixed national reference population of children from the Current Population Survey (CPS), excluding children from the state itself, and calculated the share who would be eligible (Fig.~\ref{fig:maps_eligibility}b). Because the reference population is held constant, simulated eligibility contains no endogenous information about the income, family composition, or health of children in the state being studied; its variation reflects legislated generosity and the timing of policy expansions. The design therefore does not compare children who were eligible with children who were not. It compares children exposed to more versus less generous policy environments, net of fixed state differences, birth-cohort differences, and demographic composition. 

We linked simulated eligibility to the FFCWS, whose children were born in 1998--2000, during the CHIP roll out, and followed through subsequent Medicaid expansions (Fig.~\ref{fig:maps_eligibility}c). The study oversamples unmarried-parent households in large U.S. cities, concentrating the sample on families most likely to be affected by eligibility expansions. DNAm was measured in saliva at ages 9 (2007--2010) and 15 (2014--2018). The analytic sample includes 1{,}922 children at age 9 and 1{,}910 at age 15 (Fig.~\ref{fig:attrition}; Table~\ref{tab:desc}). The exposure is cumulative eligibility: the number of survey waves in which a child was eligible for Medicaid or CHIP, up to the wave at which DNAm was measured. 

Outcomes are PCGrimAge epigenetic age acceleration (epigenetic age relative to chronological age) and DunedinPACE, which measures the pace of aging as a rate rather than an age. Both are standardized within wave, because clock estimates in years are not directly interpretable in children. All models control for chronological age in months, birth year, state of residence, race, gender, an age-by-gender interaction, methylation batch and array, and cell-type composition (see Materials and Methods). The instrument is highly relevant: a one-wave increase in simulated eligibility raises observed cumulative eligibility by 1.29 waves at age 9 and 1.23 waves at age 15 ($F = 411.7$ and $176.8$; Table~\ref{tab:firststage}).

\subsection*{Public health insurance eligibility reduces PCGrimAge epigenetic age acceleration}       

\begin{figure}[H]
    \centering
    \includegraphics[height=0.4\textheight]{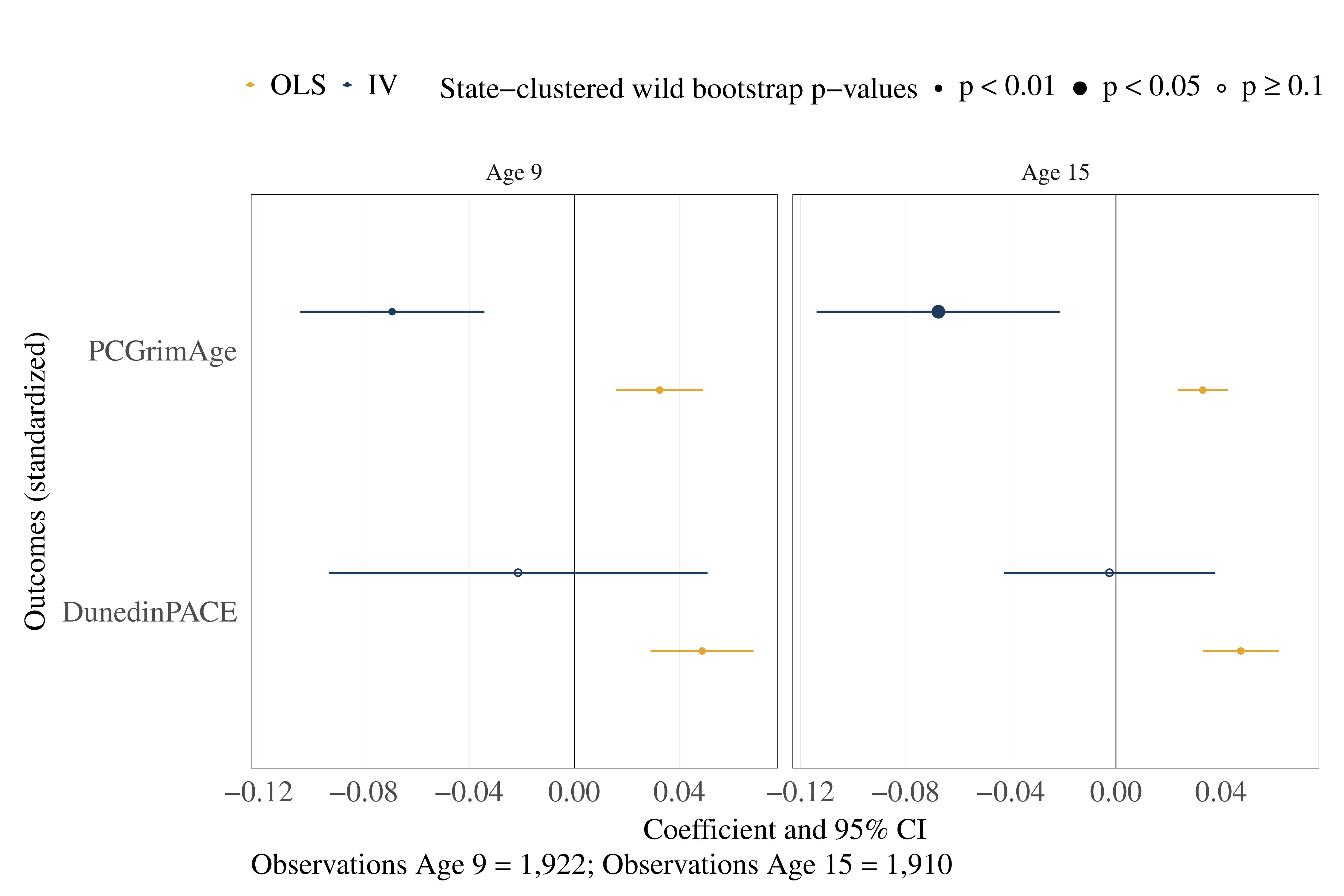}
    \caption{Causal effects of an additional wave of CHIP or Medicaid eligibility on epigenetic aging (OLS and IV estimates)}
    \label{fig:secondstage}
    \justifying
    \footnotesize{
Notes: 
In OLS specifications, treatment is observed cumulative eligibility for Medicaid/CHIP. 
In IV specifications, the endogenous treatment is observed cumulative eligibility, instrumented with simulated eligibility constructed as the cumulative fraction of children eligible for Medicaid/CHIP in a fixed national CPS sample by age, state, and year. 
Control variables include indicators for the child's chronological age in months at outcome measurement, year of birth, state of residency, gender, race, methylation processing batch, and an indicator for methylation array platform (Illumina EPIC vs.\ 450K); a continuous age-in-months-by-gender interaction; and continuous measures of DNA-methylation-derived cell-type proportions (epithelial, fibroblast, and immune-cell components).
Confidence intervals are based on standard errors clustered at the state level. 
$p$-values are obtained using a state-clustered wild bootstrap with 1{,}000 replications.
Sources: FFCWS, CPS, and Thompson~\cite{thompson2017long}.
    }
\end{figure}

Ordinary least squares (OLS) associations point in the opposite direction from the causal estimates. Children with more observed Medicaid/CHIP eligibility had faster epigenetic aging, by 3 to 5\% of a standard deviation (SD) per wave for both clocks (Fig.~\ref{fig:secondstage}). This pattern is consistent with selection: children who qualify for public insurance tend to come from more disadvantaged households, and disadvantage is itself associated with faster epigenetic aging \cite{willems2026social,schmitz2022socioeconomic}. 

The instrumental variables (IV) estimates reverse this pattern. An additional wave of eligibility reduced PCGrimAge epigenetic age acceleration by 0.069 SD at age 9 (95\% CI $-0.104$ to $-0.034$; $p = 0.005$) and by 0.068 SD at age 15 (95\% CI $-0.114$ to $-0.021$; $p = 0.031$) (Fig.~\ref{fig:secondstage}; Table~\ref{tab:second_stage}). The similar magnitudes at both ages suggest that the effect persists into adolescence, although the design cannot identify whether the relevant exposure period is prenatal, early childhood, later childhood, or cumulative. Effects on DunedinPACE were close to zero at both ages ($-0.021$ SD, 95\% CI $-0.093$ to $0.051$, at age 9; $-0.002$ SD, 95\% CI $-0.043$ to $0.038$, at age 15). Across the other epigenetic clocks available in the FFCWS, most estimates were close to zero (Fig.~\ref{fig:all_clocks}). After a Benjamini--Hochberg false-discovery-rate correction across clocks within each age \cite{benjamini1995controlling}, the PCGrimAge estimates had adjusted $p$-values of 0.065 at age 9 and 0.40 at age 15. 

The PCGrimAge estimates were robust to using self-reported insurance coverage instead of eligibility, which yielded larger estimates; to restricting the sample to children who did not move across states; and to adding polygenic indices and ancestry principal components (Figs.~\ref{fig:health_insurance}--\ref{fig:pgis}). Omitting cell-type controls left the age-15 estimate significant, but made the age-9 estimate smaller and imprecise (Fig.~\ref{fig:no_cell}). We adjust for cell-type composition because GrimAge and DunedinPACE were trained in blood, and saliva contains a mix of epithelial and immune cells \cite{qi2022cell}. Effects did not differ detectably by race or gender, although point estimates were larger for girls (Fig.~\ref{fig:hetero}).

\subsection*{Reduced smoking exposure partly accounts for the effect}

\begin{figure}[H]
    \centering
    \includegraphics[height=0.65\textheight]{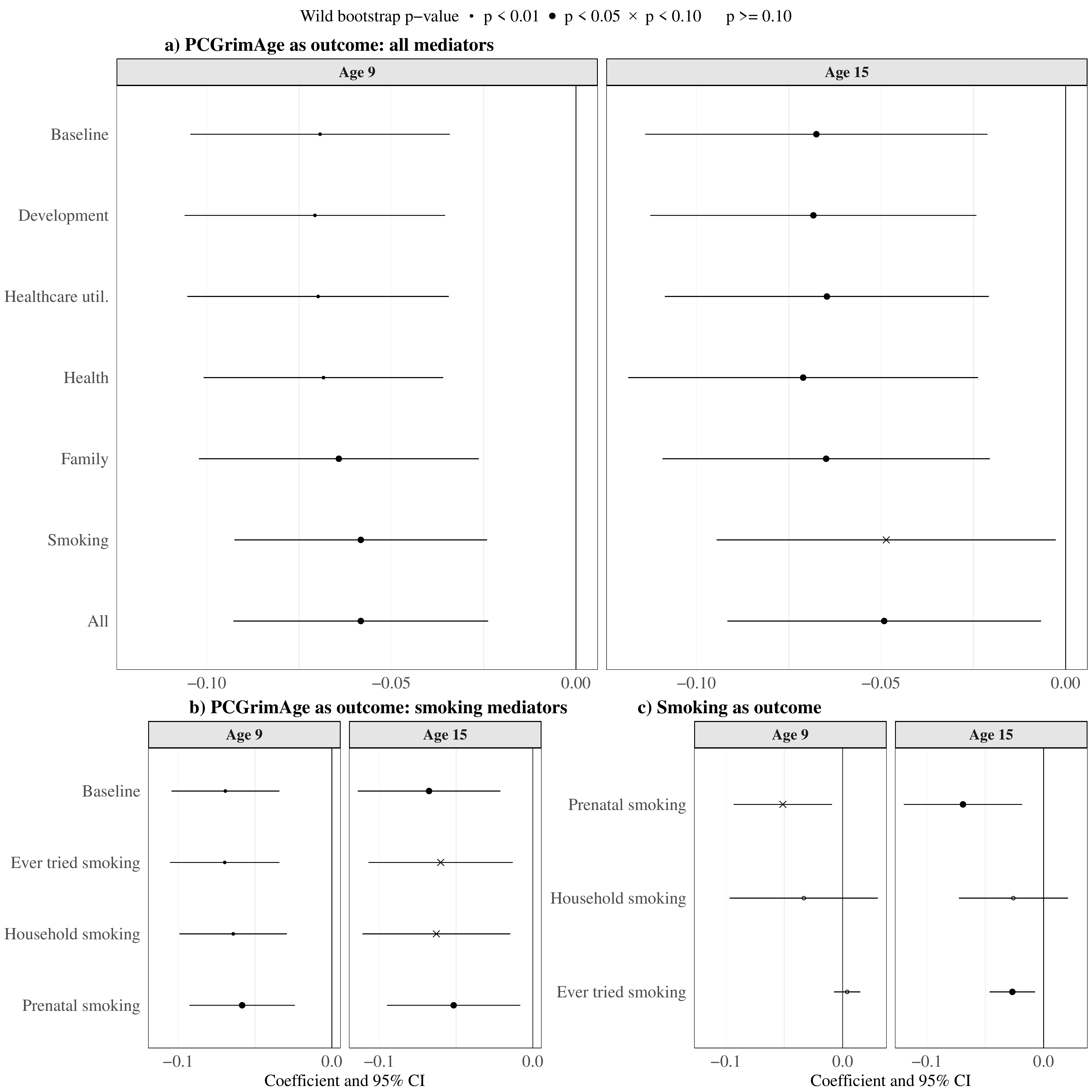}
    \caption{Mediation analysis of the effect of Medicaid/CHIP eligibility on epigenetic aging}
    \label{fig:mediation}
    \justifying
\footnotesize{Notes:
Treatment follows the IV specification and is predicted cumulative eligibility, instrumented using simulated eligibility constructed as the cumulative fraction of children eligible for Medicaid/CHIP in a fixed national CPS sample by age, state, and year.
(a) plots the IV coefficient on PCGrimAge after sequentially adding each mediator block and, in the last row, all blocks jointly.
(b) disaggregates the smoking channel into its three components.
(c) reports IV estimates on each smoking variable as the outcome.
Baseline controls as in Figure~\ref{fig:secondstage}, except (c) omits methylation processing batch and cell-type proportions, which apply only to methylation outcomes.
Confidence intervals are based on standard errors clustered at the state level. $p$-values are obtained using a state-clustered wild bootstrap with 1{,}000 replications.
Number of observations for (a) and~(b) is 1{,}922 at age~9 and 1{,}910 at age~15.
For (c), the number of observations is limited by non-missing outcome variables; details in Tables~\ref{tab:desc_controls_9} and~\ref{tab:desc_controls_15}.
Sources: FFCWS, CPS, and Thompson~\cite{thompson2017long}.}
\end{figure}

To examine potential pathways, we added five blocks of candidate mediators to the IV specification, one at a time and then jointly: smoking exposure, healthcare utilization, family relationships, self-reported health and obesity, and puberty and physical development (Fig.~\ref{fig:mediation}a; Tables~\ref{tab:mediator_construction}--\ref{tab:desc_controls_15}).  Smoking was the only block that meaningfully attenuated the PCGrimAge estimate, from $-0.069$ to $-0.058$ at age 9 (16\%) and from $-0.068$ to $-0.049$ at age 15 (28\%); each of the other blocks changed the estimate by about 7\% or less. At age 9, attenuation came mainly from maternal prenatal smoking and current household smoking; at age 15, from maternal prenatal smoking and the adolescent's own smoking (Fig.~\ref{fig:mediation}b). The persistence of the prenatal component more than a decade after exposure is consistent with evidence linking gestational tobacco exposure to long-run methylation differences in FFCWS children \cite{blostein2022polymethylation}.  Eligibility also reduced these smoking exposures when they were analyzed as outcomes (Fig.~\ref{fig:mediation}c). 

Eligibility increased healthcare utilization but had no detectable effect on body mass index, overweight, obesity, pubertal timing, or self-reported health at these ages (Fig.~\ref{fig:channels_app}). The PCGrimAge effect thus emerged before detectable changes in conventional pediatric health measures. 

    \subsection*{Discussion}
    
Childhood eligibility for public health insurance reduced PCGrimAge epigenetic age acceleration by about 0.07 SD per additional wave of eligibility. The effect was similar at ages 9 and 15, suggesting that it persists into adolescence, and was partly accounted for by reduced exposure to maternal, household, and adolescent smoking. We found no detectable effect on DunedinPACE. The magnitude of these effects is comparable to associations with other early-life conditions in the FFCWS (Table~\ref{tab:benchmark}). Children whose mothers had not completed high school had PCGrimAge values 0.11 SD higher at age 9 and 0.10 SD higher at age 15 than otherwise similar children; one additional wave of eligibility thus offsets about two-thirds of this educational gradient. The effect is also about one-third as large as associations with maternal smoking during pregnancy (0.18--0.20 SD). Because these benchmarks are associations rather than causal effects, they serve as reference points for magnitude rather than direct comparisons.

Our findings help fill a gap between two literatures. Research on the fetal and early-life origins of health shows that early conditions have persistent effects, but that clinical consequences can remain latent for decades \cite{almond2011killing,almond2018childhood,gracner2024exposure,lumey2024fetal}. Evaluations of Medicaid provide credible evidence on coverage, utilization, and later-life outcomes, but have not evaluated biological change in childhood. The result is a ``missing middle'': we increasingly observe links between early-life exposures and adult outcomes, but know much less about the biological changes that unfold between them \cite{almond2018childhood}. Prior studies linking early environments to epigenetic aging in children are largely observational; the strongest causal evidence, a randomized trial in which cash transfers to low-income families slowed the pace of epigenetic aging at age 4 \cite{raffington2026Effects}, comes from a targeted intervention in a selected sample. By combining quasi-experimental variation from a program that covers roughly half of U.S. children with epigenetic measures, we show that an implemented social policy can alter this middle stage.

These results also suggest that molecular measures can capture early effects of childhood policies that program evaluations have not yet been able to observe. Eligibility had no detectable effect on body mass index, pubertal timing, or self-reported health, yet it reduced PCGrimAge, a smoking- and mortality-linked epigenetic measure. If the molecular foundations of aging are laid down in early life, when biological systems are most plastic \cite{boyce2020genes,gladyshev2021ground}, epigenetic biomarkers may register the consequences of policy before conventional pediatric outcomes do. Evaluations that focus only on contemporaneous utilization, diagnoses, or self-reported health may therefore underestimate the benefits of childhood policies. These benefits could be substantial: early-life conditions shape the risk of chronic disease \cite{gracner2024exposure,lumey2024fetal}, and people with chronic and mental health conditions account for 90\% of the \$5.3 trillion spent annually on U.S. health care \cite{CDChealthcosts}. Our estimates do not provide a cost-benefit calculation, and epigenetic clocks should not replace clinical outcomes. They can, however, reveal early effects of social policy in populations that appear healthy by standard clinical measures.

Effects were concentrated in PCGrimAge rather than DunedinPACE. This divergence likely reflects differences in what the two measures capture. First, the measures index different features of aging. PCGrimAge estimates accumulated mortality risk from DNAm surrogates of smoking and of plasma proteins involved in inflammation, immune activation, and cardiometabolic and kidney function \cite{lu2019grimage,higgins2022pcclocks}. DunedinPACE was trained on the rate of decline in 19 biomarkers within a single adult birth cohort, an approach designed to capture the current pace of aging rather than signatures of previous exposures \cite{belsky2020quantification,belsky2022dunedinpace}. A cumulative exposure beginning at birth may be more likely to register in a measure of accumulated risk, consistent with the similar effects we observe at ages 9 and 15. Second, in children DunedinPACE tracks developmental tempo, including pubertal development and body mass index \cite{raffington2021socioeconomic}; however, our estimates show eligibility affected neither. Third, the measures differ in their sensitivity to specific exposures. In our sample, DunedinPACE is associated with parental education but only weakly with prenatal or household smoking, whereas PCGrimAge is strongly associated with both (Table~\ref{tab:benchmark}). Although tobacco exposure is a likely contributor, it accounts for less than a third of the effect, and PCGrimAge's protein surrogates could also register a reduced inflammatory or infectious burden if expanded coverage improved the management of childhood diseases \cite{kaestner2001medicaid}. 

Public health insurance is a broad intervention rather than a targeted biological treatment. Eligibility may affect children through prenatal and pediatric care, parental contact with the health system, financial protection, and health behaviors. The attenuation associated with smoking is plausible in this setting: expanded eligibility may reduce tobacco exposure through prenatal counseling, pediatric visits, reduced family stress, or changes in adolescent behavior. Because other pathways may contribute, we interpret the mediation results as suggestive evidence on mechanisms rather than a complete decomposition of the policy effect.

Several limitations remain. First, epigenetic clocks are composite biomarkers whose underlying biology is incompletely understood \cite{liu2020underlying}, particularly as it relates to childhood development \cite{gladyshev2024disagreement}. Because FFCWS does not provide CpG-level data, we could not pinpoint the specific sites or genomic regions involved, a question for future work with site-level data. Second, both clocks were trained in blood, and in FFCWS, DNAm was measured in saliva. Whereas blood consists almost entirely of immune cells, saliva in children is approximately 65\% immune and 35\% epithelial cells \cite{middleton2022saliva}, which may dilute immune-cell methylation signals of early-life exposure and inflammation \cite{willems2024self}. Blood-derived clocks also transfer imperfectly to oral tissues, even after adjustment for cell composition \cite{apsley2025cross}. Our estimates may therefore understate effects that would be observed in blood. Third, because eligibility is highly correlated across ages (Table~\ref{tab:corr}), we cannot distinguish sensitive-period from accumulation-of-risk models, a distinction that matters given evidence from the ALSPAC cohort that early-childhood adversity shapes adolescent DNAm \cite{lussier2023association}. Fourth, the IV estimates reflect effects for children whose eligibility responded to policy changes, and FFCWS overrepresents urban, low-income families, so results may not generalize to rural or higher-income populations. Fifth, the clocks were developed primarily in populations of European ancestry; however, research has shown they predict health across racial and ethnic groups \cite{lu2019grimage,lu2022dna, graf2022testing}, and our estimates are robust to ancestry adjustment and similar across groups. Finally, whether these epigenetic differences translate into later morbidity and mortality remains to be tested as cohorts age.

Despite these limitations, our results show that large-scale health policy can alter molecular signatures of aging in childhood. As epigenetic and other omics profiling become cheaper and more common in longitudinal cohorts and field experiments, combining policy variation with these data will make it possible to test how social policy becomes biologically embedded. Our results suggest that Medicaid and CHIP do more than expand coverage: they shift a mortality-linked epigenetic aging signature long before disease appears.

%%%%%%%%%%%%%%%% MAIN TEXT FIGURES %%%%%%%%%%%%%%%

\begin{figure}[H]
\centering
% LEFT COLUMN: two stacked maps
\begin{minipage}[t]{0.48\textwidth}
    \centering
    {\small\bfseries (a) Eligibility thresholds across states and years}\\[0.3em]
    {\small 1998}\\[-0.1em]

    \includegraphics[width=\textwidth]{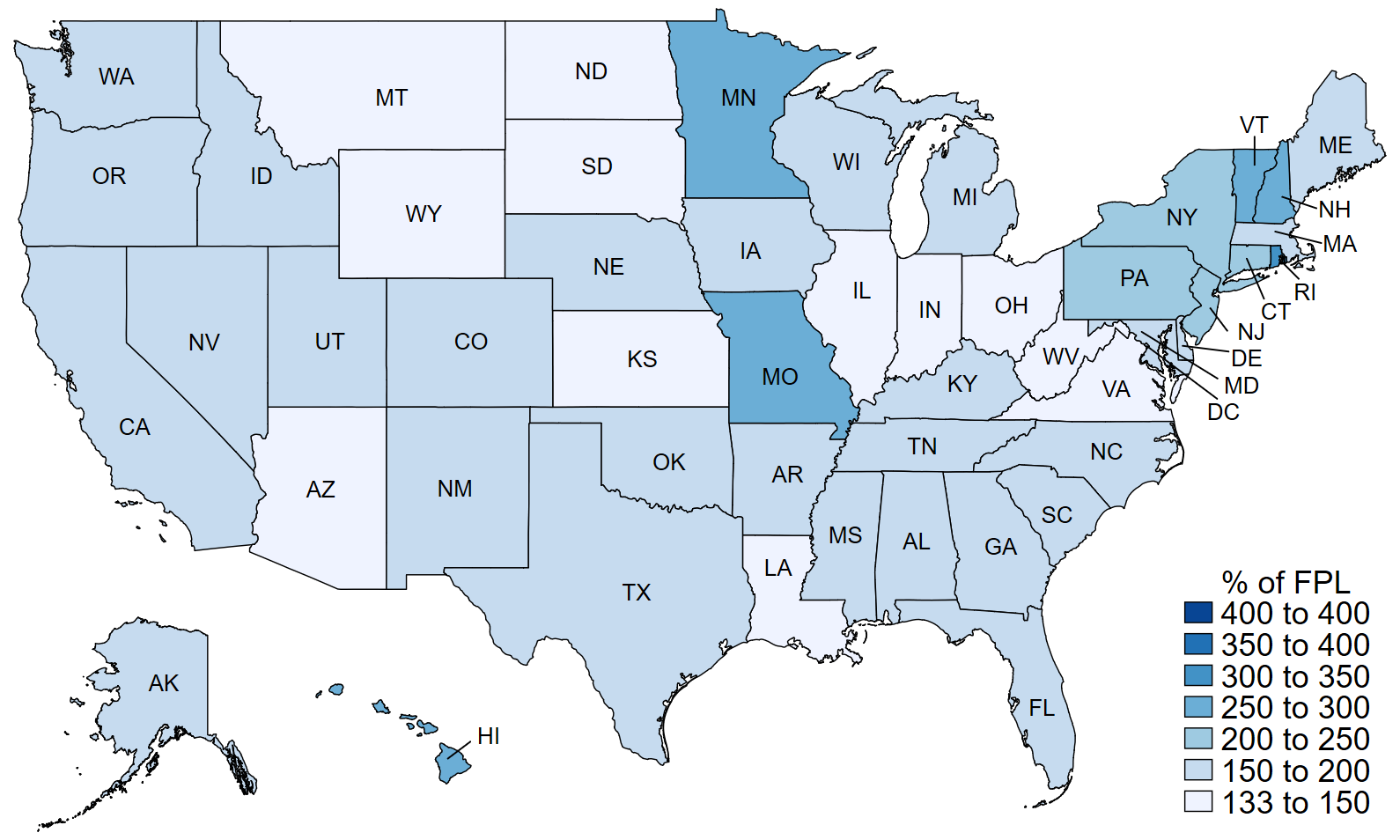}%{figures_tables/MapFPL1998.pdf}
    \vspace{0.6em}
    {\small 2018}\\[-0.1em]
    \includegraphics[width=\textwidth]{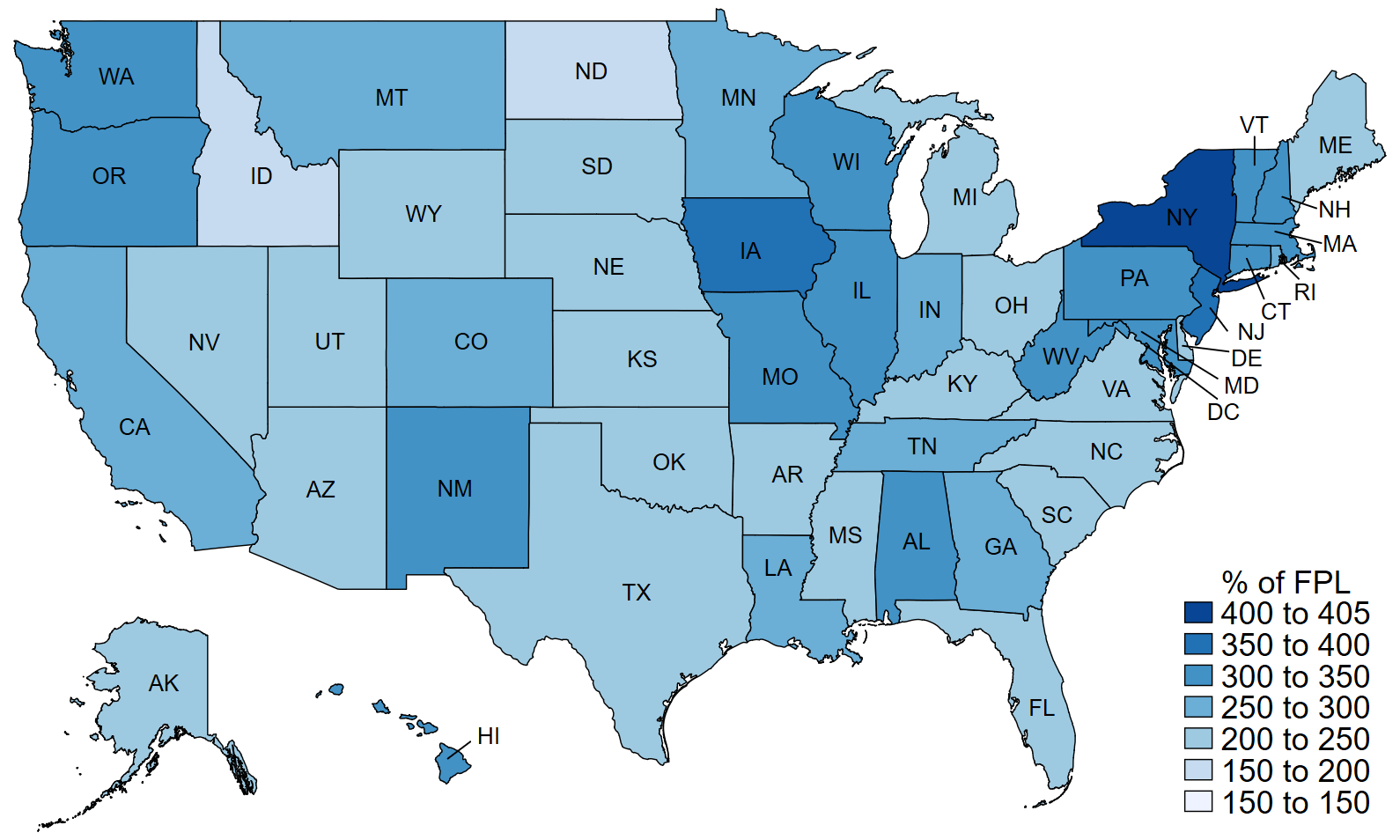}%{figures_tables/MapFPL2018.pdf}
\end{minipage}
\hfill
% RIGHT COLUMN: eligibility changes (top) + timeline (bottom)
\begin{minipage}[t]{0.48\textwidth}
    \centering
    {\small\bfseries (b) Average simulated eligibility by year and age}\\[1em]
    \includegraphics[width=\textwidth]{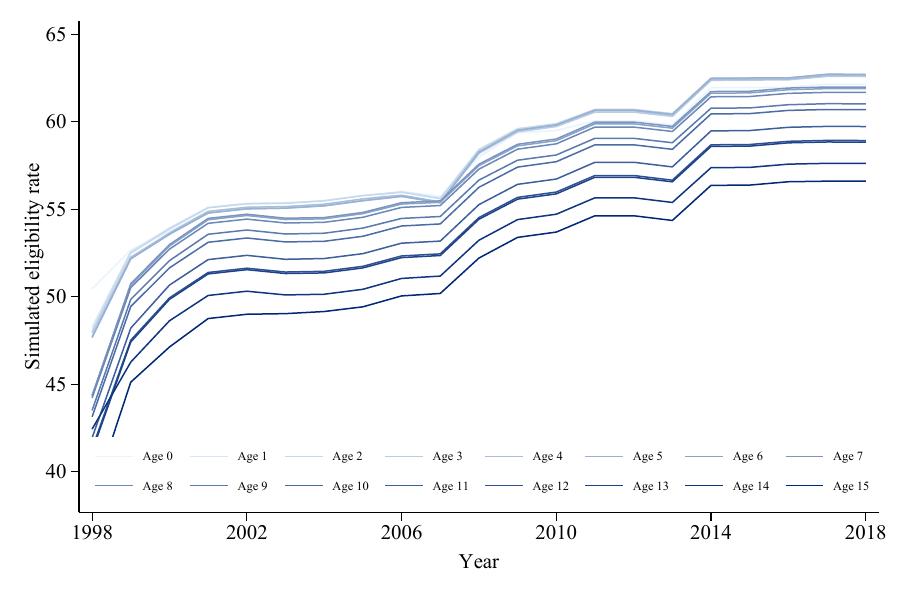}
    \vspace{.3em}
    {\small\bfseries (c) Timeline of Medicaid/CHIP and FFCWS}\\[.7em]
    \includegraphics[width=\textwidth]{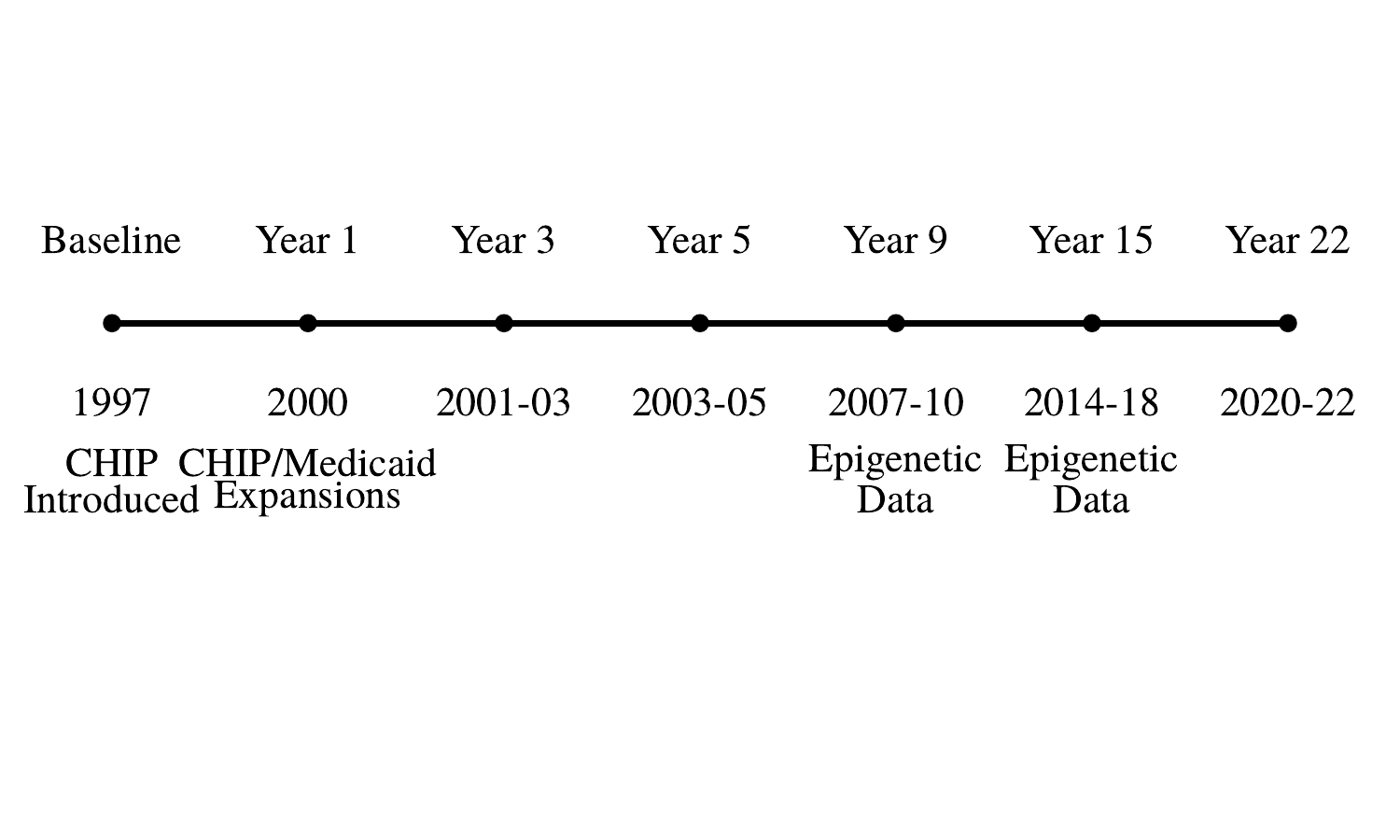}
\end{minipage}
\caption{Medicaid/CHIP eligibility thresholds relative to the Federal Poverty Line (FPL) and policy variation over time.}
\label{fig:maps_eligibility}
\justifying
\footnotesize{
 (a) Shows, for each state, the highest Medicaid/CHIP income-eligibility threshold for children, as a percentage of the Federal Poverty Line (FPL), in 1998 (top) and 2018 (bottom). 
(b) Reports average simulated Medicaid/CHIP eligibility by age and year.
 (c) Shows the timing of major Medicaid/CHIP policy changes and Future of Families and Child Wellbeing Study (FFCWS) data collection waves; labels denote FFCWS survey waves (Baseline and Years 1, 3, 5, 9, 15, and 22).
Sources: CPS and administrative eligibility rules.
}
\end{figure}

%%%%%%%%%%%%%%%% REFERENCES %%%%%%%%%%%%%%%

\clearpage % Clear all remaining figures and tables then start a new page

\bibliography{references}

@article{horvath2018dna,
  title={DNA methylation-based biomarkers and the epigenetic clock theory of ageing},
  author={Horvath, Steve and Raj, Kenneth},
  journal={Nature reviews genetics},
  volume={19},
  number={6},
  pages={371--384},
  year={2018},
  publisher={Nature Publishing Group UK London}
}

@article{horvath2013dna,
  title={DNA methylation age of human tissues and cell types},
  author={Horvath, Steve},
  journal={Genome biology},
  volume={14},
  number={10},
  pages={3156},
  year={2013},
  publisher={Springer}
}

@article{hannum2013genome,
  title={Genome-wide methylation profiles reveal quantitative views of human aging rates},
  author={Hannum, Gregory and Guinney, Justin and Zhao, Ling and Zhang, LI and Hughes, Guy and Sadda, SriniVas and Klotzle, Brandy and Bibikova, Marina and Fan, Jian-Bing and Gao, Yuan and others},
  journal={Molecular cell},
  volume={49},
  number={2},
  pages={359--367},
  year={2013},
  publisher={Elsevier}
}

@article{levine2018epigenetic,
  title={An epigenetic biomarker of aging for lifespan and healthspan},
  author={Levine, Morgan E and Lu, Ake T and Quach, Austin and Chen, Brian H and Assimes, Themistocles L and Bandinelli, Stefania and Hou, Lifang and Baccarelli, Andrea A and Stewart, James D and Li, Yun and others},
  journal={Aging (albany NY)},
  volume={10},
  number={4},
  pages={573},
  year={2018}
}

@article{horvath2018epigenetic,
  title={Epigenetic clock for skin and blood cells applied to Hutchinson Gilford Progeria Syndrome and ex vivo studies},
  author={Horvath, Steve and Oshima, Junko and Martin, George M and Lu, Ake T and Quach, Austin and Cohen, Howard and Felton, Sarah and Matsuyama, Mieko and Lowe, Donna and Kabacik, Sylwia and others},
  journal={Aging (Albany NY)},
  volume={10},
  number={7},
  pages={1758},
  year={2018}
}

@article{belsky2020quantification,
  title={Quantification of the pace of biological aging in humans through a blood test, the DunedinPoAm DNA methylation algorithm},
  author={Belsky, Daniel W and Caspi, Avshalom and Arseneault, Louise and Baccarelli, Andrea and Corcoran, David L and Gao, Xu and Hannon, Eiliss and Harrington, Hona Lee and Rasmussen, Line JH and Houts, Renate and others},
  journal={elife},
  volume={9},
  pages={e54870},
  year={2020},
  publisher={eLife Sciences Publications, Ltd}
}

@article{mclanahan2011future,
  title={The future of families and child wellbeing study (FFCWS), public use, United States, 1998-2017},
  author={McLanahan, Sara and Garfinkel, Irwin and Waldfogel, Jane and Edin, Kathryn},
  journal={(No Title)},
  year={2011},
  publisher={ICPSR-Interuniversity Consortium for Political and Social Research}
}

@article{reichman2001fragile,
  title={Fragile families: Sample and design},
  author={Reichman, Nancy E and Teitler, Julien O and Garfinkel, Irwin and McLanahan, Sara S},
  journal={Children and Youth Services Review},
  volume={23},
  number={4-5},
  pages={303--326},
  year={2001},
  publisher={Elsevier}
}

@article{polivka1996data,
  title={Data watch: The redesigned current population survey},
  author={Polivka, Anne E},
  journal={Journal of Economic Perspectives},
  volume={10},
  number={3},
  pages={169--180},
  year={1996},
  publisher={American Economic Association}
}

@article{currie1996saving,
  title={Saving babies: The efficacy and cost of recent changes in the Medicaid eligibility of pregnant women},
  author={Currie, Janet and Gruber, Jonathan},
  journal={Journal of political Economy},
  volume={104},
  number={6},
  pages={1263--1296},
  year={1996},
  publisher={The University of Chicago Press}
}

@article{thompson2017long,
  title={The long-term health impacts of Medicaid and CHIP},
  author={Thompson, Owen},
  journal={Journal of health economics},
  volume={51},
  pages={26--40},
  year={2017},
  publisher={Elsevier}
}

@misc{ssa2013supplement,
  author       = {Social Security Administration},
  title        = {Annual Statistical Supplement to the Social Security Bulletin, 2012},
  year         = {2013},
  note         = {Table 5, p. A14},
  howpublished = {\url{https://www.ssa.gov/policy/docs/statcomps/supplement/2012/}}
}

@article{gruber2008crowd,
  title={Crowd-out 10 years later: Have recent public insurance expansions crowded out private health insurance?},
  author={Gruber, Jonathan and Simon, Kosali},
  journal={Journal of health economics},
  volume={27},
  number={2},
  pages={201--217},
  year={2008},
  publisher={Elsevier}
}

@article{brown2020long,
  title={Long-term impacts of childhood Medicaid expansions on outcomes in adulthood},
  author={Brown, David W and Kowalski, Amanda E and Lurie, Ithai Z},
  journal={The Review of economic studies},
  volume={87},
  number={2},
  pages={792--821},
  year={2020},
  publisher={Oxford University Press}
}

@article{schmitz2022utero,
  title={In utero exposure to the Great Depression is reflected in late-life epigenetic aging signatures},
  author={Schmitz, Lauren L and Duque, Valentina},
  journal={Proceedings of the National Academy of Sciences},
  volume={119},
  number={46},
  pages={e2208530119},
  year={2022},
  publisher={National Academy of Sciences}
}

@article{cheng2024accelerated,
  title={Accelerated biological aging six decades after prenatal famine exposure},
  author={Cheng, Mengling and Conley, Dalton and Kuipers, Tom and Li, Chihua and Ryan, Calen P and Taeubert, M Jazmin and Wang, Shuang and Wang, Tian and Zhou, Jiayi and Schmitz, Lauren L and others},
  journal={Proceedings of the National Academy of Sciences},
  volume={121},
  number={24},
  pages={e2319179121},
  year={2024},
  publisher={National Academy of Sciences}
}

@book{angrist2009mostly,
  title={Mostly harmless econometrics: An empiricist's companion},
  author={Angrist, Joshua D and Pischke, J{\"o}rn-Steffen},
  year={2009},
  publisher={Princeton university press}
}

@article{cameron2008bootstrap,
 title={Bootstrap-Based Improvements for Inference with Clustered Errors},
 author={Cameron, A. Colin and Gelbach, Jonah B. and Miller, Douglas L.},
 journal={The Review of Economics and Statistics},
 volume={90},
 number={3},
 pages={414--427},
 year={2008},
 publisher={MIT Press}
 }

@article{almond2011killing,
  title={Killing me softly: The fetal origins hypothesis},
  author={Almond, Douglas and Currie, Janet},
  journal={Journal of economic perspectives},
  volume={25},
  number={3},
  pages={153--172},
  year={2011},
  publisher={American Economic Association}
}

@article{aizer2007public,
  title={Public health insurance, program take-up, and child health},
  author={Aizer, Anna},
  journal={The Review of Economics and Statistics},
  volume={89},
  number={3},
  pages={400--415},
  year={2007},
  publisher={The MIT Press}
}

@article{currie1996health,
  title={Health insurance eligibility, utilization of medical care, and child health},
  author={Currie, Janet and Gruber, Jonathan},
  journal={The Quarterly Journal of Economics},
  volume={111},
  number={2},
  pages={431--466},
  year={1996},
  publisher={MIT Press}
}

@article{howell2012impact,
  title={The impact of the Medicaid/CHIP expansions on children: a synthesis of the evidence},
  author={Howell, Embry M and Kenney, Genevieve M},
  journal={Medical Care Research and Review},
  volume={69},
  number={4},
  pages={372--396},
  year={2012},
  publisher={Sage Publications Sage CA: Los Angeles, CA}
}

@article{bermudez2005relationship,
  title={The relationship between SCHIP enrollment and hospitalizations for ambulatory care sensitive conditions in California},
  author={Bermudez, Dustin and Baker, Laurence Claude},
  journal={Journal of Health Care for the Poor and Underserved},
  volume={16},
  number={1},
  pages={96--110},
  year={2005},
  publisher={Johns Hopkins University Press}
}

@article{kaestner2001medicaid,
  title={Medicaid eligibility and the incidence of ambulatory care sensitive hospitalizations for children},
  author={Kaestner, Robert and Joyce, Ted and Racine, Andrew},
  journal={Social Science \& Medicine},
  volume={52},
  number={2},
  pages={305--313},
  year={2001},
  publisher={Elsevier}
}

@article{szilagyi2006improved,
  title={Improved asthma care after enrollment in the State Children's Health Insurance Program in New York},
  author={Szilagyi, Peter G and Dick, Andrew W and Klein, Jonathan D and Shone, Laura P and Zwanziger, Jack and Bajorska, Alina and Yoos, H Lorrie},
  journal={Pediatrics},
  volume={117},
  number={2},
  pages={486--496},
  year={2006},
  publisher={American Academy of Pediatrics}
}

@techreport{CMS, author = {{Centers for Medicare and Medicaid Services}}, title = {November 2025: Medicaid and {CHIP} Eligibility Operations and Enrollment Snapshot}, institution = {Center for Medicaid and CHIP Services}, year = {2026}, address = {Baltimore, Maryland}, month = {February}, url = {https://www.medicaid.gov/resources-for-states/downloads/eligib-oper-and-enrol-snap-nov2025.pdf}
}

@article{benjamini1995controlling,
  title={Controlling the false discovery rate: A practical and powerful approach to multiple testing},
  author={Benjamini, Yoav and Hochberg, Yosef},
  journal={Journal of the Royal Statistical Society: Series B},
  volume={57},
  number={1},
  pages={289--300},
  year={1995}
}

@article{lu2019grimage,
  title   = {{DNA} methylation {GrimAge} strongly predicts lifespan and healthspan},
  author  = {Lu, Ake T. and Quach, Austin and Wilson, James G. and Reiner, Alex P. and Aviv, Abraham and Raj, Kenneth and Hou, Lifang and Baccarelli, Andrea A. and Li, Yun and Stewart, James D. and Whitsel, Eric A. and Assimes, Themistocles L. and Ferrucci, Luigi and Horvath, Steve},
  journal = {Aging},
  volume  = {11},
  number  = {2},
  pages   = {303--327},
  year    = {2019},
  doi     = {10.18632/aging.101684}
}

@article{higgins2022pcclocks,
  title   = {A computational solution for bolstering reliability of epigenetic clocks: Implications for clinical trials and longitudinal tracking},
  author  = {Higgins-Chen, Albert T. and Thrush, Kyra L. and Wang, Yunzhang and Minteer, Christopher J. and Kuo, Pei-Lun and Wang, Meng and Niimi, Peter and Sturm, Gabriel and Lin, Jue and Moore, Ann Zenobia and Bandinelli, Stefania and Vinkers, Christiaan H. and Vermetten, Eric and Rutten, Bart P. F. and Geuze, Elbert and Okhuijsen-Pfeifer, Cynthia and van der Horst, Marte Z. and Schreiter, Stefanie and Gutwinski, Stefan and Luykx, Jurjen J. and Picard, Martin and Ferrucci, Luigi and Crimmins, Eileen M. and Boks, Marco P. and Hagg, Sara and Hu-Seliger, Tina T. and Levine, Morgan E.},
  journal = {Nature Aging},
  volume  = {2},
  number  = {7},
  pages   = {644--661},
  year    = {2022},
  doi     = {10.1038/s43587-022-00248-2}
}

@article{belsky2022dunedinpace,
  title   = {{DunedinPACE}, a {DNA} methylation biomarker of the pace of aging},
  author  = {Belsky, Daniel W. and Caspi, Avshalom and Corcoran, David L. and Sugden, Karen and Poulton, Richie and Arseneault, Louise and Baccarelli, Andrea and Chamarti, Kartik and Gao, Xu and Hannon, Eilis and Harrington, Hona Lee and Houts, Renate and Kothari, Meeraj and Kwon, Dayoon and Mill, Jonathan and Schwartz, Joel and Vokonas, Pantel and Wang, Cuicui and Williams, Benjamin S. and Moffitt, Terrie E.},
  journal = {eLife},
  volume  = {11},
  pages   = {e73420},
  year    = {2022},
  doi     = {10.7554/eLife.73420}
}

@article{east2023multigenerational,
  title={Multigenerational Impacts of Childhood Access to the Safety Net: Early Life Exposure to {M}edicaid and the Next Generation's Health},
  author={East, Chloe N. and Miller, Sarah and Page, Marianne and Wherry, Laura R.},
  journal={American Economic Review},
  volume={113},
  number={1},
  pages={98--135},
  year={2023},
  publisher={American Economic Association}
}

@article{mcewen2020pedbe,
  title={The PedBE clock accurately estimates DNA methylation age in pediatric buccal cells},
  author={McEwen, Lisa M and O’Donnell, Kieran J and McGill, Megan G and Edgar, Rachel D and Jones, Meaghan J and MacIsaac, Julia L and Lin, David Tse Shen and Ramadori, Katia and Morin, Alexander and Gladish, Nicole and others},
  journal={Proceedings of the National Academy of Sciences},
  volume={117},
  number={38},
  pages={23329--23335},
  year={2020},
  publisher={National Academy of Sciences}
}

@article{schmitz2022socioeconomic,
  title={The socioeconomic gradient in epigenetic ageing clocks: evidence from the multi-ethnic study of atherosclerosis and the health and retirement study},
  author={Schmitz, Lauren L and Zhao, Wei and Ratliff, Scott M and Goodwin, Julia and Miao, Jiacheng and Lu, Qiongshi and Guo, Xiuqing and Taylor, Kent D and Ding, Jingzhong and Liu, Yongmei and others},
  journal={Epigenetics},
  volume={17},
  number={6},
  pages={589--611},
  year={2022},
  publisher={Taylor \& Francis}
}

@article{barker1990fetal,
  title={The fetal and infant origins of adult disease},
  author={Barker, David J},
  journal={BMJ: British Medical Journal},
  volume={301},
  number={6761},
  pages={1111},
  year={1990}
}

@article{perera2020role,
  title={The role of environmental exposures and the epigenome in health and disease},
  author={Perera, Bambarendage PU and Faulk, Christopher and Svoboda, Laurie K and Goodrich, Jaclyn M and Dolinoy, Dana C},
  journal={Environmental and Molecular Mutagenesis},
  volume={61},
  number={1},
  pages={176--192},
  year={2020},
  publisher={Wiley Online Library}
}

@article{gladyshev2021ground,
  title={The ground zero of organismal life and aging},
  author={Gladyshev, Vadim N},
  journal={Trends in molecular medicine},
  volume={27},
  number={1},
  pages={11--19},
  year={2021},
  publisher={Elsevier}
}

@article{boyce2020genes,
  title={Genes and environments, development and time},
  author={Boyce, W Thomas and Sokolowski, Marla B and Robinson, Gene E},
  journal={Proceedings of the National Academy of Sciences},
  volume={117},
  number={38},
  pages={23235--23241},
  year={2020},
  publisher={National Academy of Sciences}
}

@article{gracner2024exposure,
  title={Exposure to sugar rationing in the first 1000 days of life protected against chronic disease},
  author={Gracner, Tadeja and Boone, Claire and Gertler, Paul J},
  journal={Science},
  volume={386},
  number={6725},
  pages={1043--1048},
  year={2024},
  publisher={American Association for the Advancement of Science}
}

@article{lumey2024fetal,
  title={Fetal exposure to the Ukraine famine of 1932--1933 and adult type 2 diabetes mellitus},
  author={Lumey, LH and Li, Chihua and Khalangot, Mykola and Levchuk, Nataliia and Wolowyna, Oleh},
  journal={Science},
  volume={385},
  number={6709},
  pages={667--671},
  year={2024},
  publisher={American Association for the Advancement of Science}
}

@misc{CDChealthcosts,
  author       = {{Centers for Disease Control and Prevention}},
  title        = {Fast Facts: Health and Economic Costs of Chronic Conditions},
  howpublished = {\url{https://www.cdc.gov/chronic-disease/data-research/facts-stats}},
  year         = {2026},
  note         = {Accessed November 25, 2026}
}

@article{oblak2021systematic,
  title={A systematic review of biological, social and environmental factors associated with epigenetic clock acceleration},
  author={Oblak, Lara and van der Zaag, Jeroen and Higgins-Chen, Albert T and Levine, Morgan E and Boks, Marco P},
  journal={Ageing research reviews},
  volume={69},
  pages={101348},
  year={2021},
  publisher={Elsevier}
}

@article{raffington2021socioeconomic,
  title={Socioeconomic disadvantage and the pace of biological aging in children},
  author={Raffington, Laurel and Belsky, Daniel W and Kothari, Meeraj and Malanchini, Margherita and Tucker-Drob, Elliot M and Harden, K Paige},
  journal={Pediatrics},
  volume={147},
  number={6},
  year={2021},
  publisher={American Academy of Pediatrics}
}

@article{liu2020underlying,
  title={Underlying features of epigenetic aging clocks in vivo and in vitro},
  author={Liu, Zuyun and Leung, Diana and Thrush, Kyra and Zhao, Wei and Ratliff, Scott and Tanaka, Toshiko and Schmitz, Lauren L and Smith, Jennifer A and Ferrucci, Luigi and Levine, Morgan E},
  journal={Aging cell},
  volume={19},
  number={10},
  pages={e13229},
  year={2020},
  publisher={Wiley Online Library}
}

@article{lussier2023association,
  title={Association between the timing of childhood adversity and epigenetic patterns across childhood and adolescence: findings from the Avon Longitudinal Study of Parents and Children (ALSPAC) prospective cohort},
  author={Lussier, Alexandre A and Zhu, Yiwen and Smith, Brooke J and Cerutti, Janine and Fisher, Jonah and Melton, Phillip E and Wood, Natasha M and Cohen-Woods, Sarah and Huang, Rae-Chi and Mitchell, Colter and others},
  journal={The Lancet Child \& Adolescent Health},
  volume={7},
  number={8},
  pages={532--543},
  year={2023},
  publisher={Elsevier}
}

@article{blostein2022polymethylation,
  title={Polymethylation scores for prenatal maternal smoke exposure persist until age 15 and are detected in saliva in the Fragile Families and Child Wellbeing cohort},
  author={Blostein, Freida A and Fisher, Jonah and Dou, John and Schneper, Lisa and Ware, Erin B and Notterman, Daniel A and Mitchell, Colter and Bakulski, Kelly M},
  journal={Epigenetics},
  volume={17},
  number={13},
  pages={2223--2240},
  year={2022},
  publisher={Taylor \& Francis}
}

@article{mitchell2016dna,
  title={DNA methylation, early life environment, and health outcomes},
  author={Mitchell, Colter and Schneper, Lisa M and Notterman, Daniel A},
  journal={Pediatric research},
  volume={79},
  number={1},
  pages={212--219},
  year={2016},
  publisher={Nature Publishing Group}
}

@article{moqri2023biomarkers,
  title={Biomarkers of aging for the identification and evaluation of longevity interventions},
  author={Moqri, Mahdi and Herzog, Chiara and Poganik, Jesse R and Justice, Jamie and Belsky, Daniel W and Higgins-Chen, Albert and Moskalev, Alexey and Fuellen, Georg and Cohen, Alan A and Bautmans, Ivan and others},
  journal={Cell},
  volume={186},
  number={18},
  pages={3758--3775},
  year={2023},
  publisher={Elsevier}
}

@article{sehgal2024dnam,
  title={DNAm aging biomarkers are responsive: Insights from 51 longevity interventional studies in humans},
  author={Sehgal, Raghav and Borrus, Daniel and Kasamato, Jessica and Armstrong, Jenel F and Gonzalez, John and Markov, Yaroslav and Priyanka, Ahana and Smith, Ryan and Carreras, Nat{\`a}lia and Dwaraka, Varun B and others},
  journal={BioRxiv},
  pages={2024--10},
  year={2024},
  publisher={Cold Spring Harbor Laboratory}
}

@article{perri2025expert,
  title={An expert consensus statement on biomarkers of aging for use in intervention studies},
  author={Perri, Giorgia and French, Chloe and Agostinis-Sobrinho, C{\'e}sar and Anand, Atul and Antarianto, Radiana Dhewayani and Arai, Yasumichi and Baur, Joseph A and Cauli, Omar and Clivaz-Duc, Morgane and Colloca, Giuseppe and others},
  journal={The Journals of Gerontology, Series A: Biological Sciences and Medical Sciences},
  volume={80},
  number={5},
  pages={glae297},
  year={2025},
  publisher={Oxford University Press US}
}

@article{raffington2024associations,
  title={Associations of DNA-methylation measures of biological aging with social disparities in child and adolescent mental health},
  author={Raffington, Laurel and Tanksley, Peter T and Vinnik, Liza and Sabhlok, Aditi and Patterson, Megan W and Mallard, Travis and Malanchini, Margherita and Ayorech, Ziada and Tucker-Drob, Elliot M and Paige Harden, Kathryn},
  journal={Clinical Psychological Science},
  volume={12},
  number={4},
  pages={551--562},
  year={2024},
  publisher={SAGE Publications Sage CA: Los Angeles, CA}
}

@article{moffitt2017longitudinal,
  title={The longitudinal study of aging in human young adults: knowledge gaps and research agenda},
  author={Moffitt, Terrie E and Belsky, Daniel W and Danese, Andrea and Poulton, Richie and Caspi, Avshalom},
  journal={Journals of Gerontology Series A: Biomedical Sciences and Medical Sciences},
  volume={72},
  number={2},
  pages={210--215},
  year={2017},
  publisher={Oxford University Press US}
}

@article{qi2022cell,
  title={Cell-type heterogeneity: Why we should adjust for it in epigenome and biomarker studies},
  author={Qi, Luo and Teschendorff, Andrew E},
  journal={Clinical Epigenetics},
  volume={14},
  number={1},
  pages={31},
  year={2022},
  publisher={Springer}
}

@article{akimova2021gene,
  title={Gene-environment dependencies lead to collider bias in models with polygenic scores},
  author={Akimova, Evelina T and Breen, Richard and Brazel, David M and Mills, Melinda C},
  journal={Scientific Reports},
  volume={11},
  number={1},
  pages={9457},
  year={2021},
  publisher={Nature Publishing Group UK London}
}

@article{Gelbach2016,
  title = {When {{Do Covariates Matter}}? {{And Which Ones}}, and {{How Much}}?},
  author = {Gelbach, Jonah B},
  year={2016},
  date = {2016-04-22},
  journal = {Journal of Labor Economics},
  volume = {34},
  number = {2},
  pages = {509--543},
  publisher = {University of Chicago PressChicago, IL},
  issn = {0734-306X},
  doi = {10.1086/683668},
  url = {http://www.journals.uchicago.edu/doi/full/10.1086/683668},
  urldate = {2016-05-12},
  langid = {english}
}

@article{IMAI2011,
  title = {Unpacking the Black Box of Causality: Learning about Causal Mechanisms from Experimental and Observational Studies},
  author = {Imai, Kosuke and Keele, Luke and Tingley, Dustin and Yamamoto, Teppei},
  year={2011},
  date = {2011-11-10},
  journal = {American Political Science Review},
  volume = {105},
  number = {04},
  pages = {765--789},
  issn = {0003-0554},
  doi = {10.1017/S0003055411000414},
  url = {http://www.journals.cambridge.org/abstract_S0003055411000414},
}

@article{nguyen2021Clarifying,
  title = {Clarifying Causal Mediation Analysis for the Applied Researcher: {{Defining}} Effects Based on What We Want to Learn},
  shorttitle = {Clarifying Causal Mediation Analysis for the Applied Researcher},
  author = {Nguyen, Trang Quynh and Schmid, Ian and Stuart, Elizabeth A.},
  year = {2021},
  journal = {Psychological Methods},
  volume = {26},
  pages = {255--271},
  publisher = {American Psychological Association},
  location = {US},
  issn = {1939-1463},
  doi = {10.1037/met0000299},
}

@article{vanderweele2016Mediation,
  title = {Mediation {{Analysis}}: {{A Practitioner}}'s {{Guide}}},
  shorttitle = {Mediation {{Analysis}}},
  author = {VanderWeele, Tyler J.},
  year={2016},
  date = {2016-03-18},
  journal = {Annual Review of Public Health},
  shortjournal = {Annu. Rev. Public Health},
  volume = {37},
  number = {1},
  pages = {17--32},
  issn = {0163-7525, 1545-2093},
  doi = {10.1146/annurev-publhealth-032315-021402},
  url = {https://www.annualreviews.org/doi/10.1146/annurev-publhealth-032315-021402},
  urldate = {2026-05-18},
  langid = {english},
}

@article{willems2026social,
  title={Social determinants of health and epigenetic clocks: a systematic review and meta-analysis of 140 studies},
  author={Willems, Y. E. and Rezaki, A. D. and Aikins, M. and Bahl, A. and Wu, Q. and Belsky, D. W. and others and Raffington, L.},
  journal={Nature Human Behaviour},
  year={2026},
  doi={10.1038/s41562-026-02477-6}
}

@article{almond2018childhood,
  title={Childhood Circumstances and Adult Outcomes: Act II},
  author={Almond, Douglas and Currie, Janet and Duque, Valentina},
  journal={Journal of Economic Literature},
  volume={56},
  number={4},
  pages={1360--1446},
  year={2018},
  doi={10.1257/jel.20171164}
}

@article{menta2025aggregating,
  title={Aggregating epigenetic clocks to study human capital formation},
  author={Menta, Giorgia and Biroli, Pietro and Mehta, Divya and D'Ambrosio, Conchita and Cobb-Clark, Deborah},
  journal={arXiv preprint arXiv:2509.14422},
  year={2025}
}

@article{lu2022dna,
  title={DNA methylation GrimAge version 2},
  author={Lu, Ake T and Binder, Alexandra M and Zhang, Joshua and Yan, Qi and Reiner, Alex P and Cox, Simon R and Corley, Janie and Harris, Sarah E and Kuo, Pei-Lun and Moore, Ann Z and others},
  journal={Aging (Albany NY)},
  volume={14},
  number={23},
  pages={9484},
  year={2022}
}

@article{raffington2026Effects,
	title = {Effects of a randomized controlled trial of unconditional cash transfers on epigenetic measures of ageing and cognition in children and mothers},
	issn = {2397-3374},
	url = {https://www.nature.com/articles/s41562-026-02568-4},
	doi = {10.1038/s41562-026-02568-4},
	urldate = {2026-09-11},
	journal = {Nature Human Behaviour},
	publisher = {Nature Publishing Group},
	author = {Raffington, Laurel and Willems, Yayouk E. and Sperber, Jessica F. and Zarandooz, Sepideh and Costanzo, Molly A. and Notterman, Daniel A. and Mitchell, Colter and Tucker-Drob, Elliot M. and Duncan, Greg J. and Fox, Nathan A. and Gennetian, Lisa A. and Magnuson, Katherine A. and Troller-Renfree, Sonya V. and Yoshikawa, Hirokazu and Binder, Elisabeth B. and Harden, K. Paige and Noble, Kimberly G.},
	month = sep,
	year = {2026},
	pages = {1--14},
}

@article{scorza2026epigenetic,
  title={Epigenetic Clocks as Biomarkers of Early-Life Development: State of the Field and Opportunities},
  author={Scorza, Pamela and Anthony-Sawyerr, Mychal and Gilmore, Monique G and Goralsky, Julia Ann and O'Donnell, Kieran J and Belsky, Daniel W},
  journal={Annual Review of Developmental Psychology},
  volume={8},
  year={2026},
  publisher={Annual Reviews}
}

@article{gladyshev2024disagreement,
  title={Disagreement on foundational principles of biological aging},
  author={Gladyshev, Vadim N and Anderson, Benjamin and Barlit, Hanna and Barr{\'e}, Benjamin and Beck, Samuel and Behrouz, Bahareh and Belsky, Daniel W and Chaix, Amandine and Chamoli, Manish and Chen, Brian H and others},
  journal={PNAS nexus},
  volume={3},
  number={12},
  pages={pgae499},
  year={2024},
  publisher={Proceedings of the National Academy of Sciences}
}

@article{graf2022testing,
  title={Testing Black-White disparities in biological aging among older adults in the United States: analysis of DNA-methylation and blood-chemistry methods},
  author={Graf, Gloria H and Crowe, Christopher L and Kothari, Meeraj and Kwon, Dayoon and Manly, Jennifer J and Turney, Indira C and Valeri, Linda and Belsky, Daniel W},
  journal={American journal of epidemiology},
  volume={191},
  number={4},
  pages={613--625},
  year={2022},
  publisher={Oxford University Press}
}

@article{apsley2025cross,
  author  = {Apsley, Abner T. and Ye, Qiaofeng and Caspi, Avshalom and Chiaro, Christopher and Etzel, Laura and Hastings, Waylon J. and Heim, Christine M. and Kozlosky, J. and Noll, J. G. and Schreier, H. M. C. and Shenk, C. E. and Sugden, K. and Shalev, I.},
  title   = {Cross-tissue comparison of epigenetic aging clocks in humans},
  journal = {Aging Cell},
  year    = {2025},
  volume  = {24},
  number  = {4},
  pages   = {e14451},
  doi     = {10.1111/acel.14451}
}

@article{middleton2022saliva,
  title={Saliva cell type DNA methylation reference panel for epidemiological studies in children},
  author={Middleton, Lauren YM and Dou, John and Fisher, Jonah and Heiss, Jonathan A and Nguyen, Vy K and Just, Allan C and Faul, Jessica and Ware, Erin B and Mitchell, Colter and Colacino, Justin A and others},
  journal={Epigenetics},
  volume={17},
  number={2},
  pages={161--177},
  year={2022},
  publisher={Taylor \& Francis}
}

@article{willems2024self,
  author  = {Willems, Y. E. and deSteiguer, A. and Tanksley, P. T. and Vinnik, L. and Fraemke, D. and Okbay, A. and Richter, D. and Wagner, G. G. and Hertwig, R. and Koellinger, P. and Tucker-Drob, E. M. and Harden, K. P. and Raffington, L.},
  title   = {Self-control is associated with health-relevant disparities in buccal {DNA}-methylation measures of biological aging in older adults},
  journal = {Clinical Epigenetics},
  year    = {2024},
  volume  = {16},
  number  = {1},
  pages   = {22},
  doi     = {10.1186/s13148-024-01637-7}
}

@article{taddess2026early,
  title={The Early Origins of Biological Aging: Maternal Income, Education, and DNA Methylation Patterns at Ages 9--15},
  author={Taddess, Beza},
  journal={Demography},
  pages={12908491},
  year={2026},
  publisher={Duke University Press}
}

@article{schmitz2023associations,
  title={Associations of early-life adversity with later-life epigenetic aging profiles in the multi-ethnic study of atherosclerosis},
  author={Schmitz, Lauren L and Duffie, Elizabeth and Zhao, Wei and Ratliff, Scott M and Ding, Jingzhong and Liu, Yongmei and Merkin, Sharon Stein and Smith, Jennifer A and Seeman, Teresa},
  journal={American Journal of Epidemiology},
  volume={192},
  number={12},
  pages={1991--2005},
  year={2023},
  publisher={Oxford University Press}
}

@article{marioni2015dna,
  title={DNA methylation age of blood predicts all-cause mortality in later life},
  author={Marioni, Riccardo E and Shah, Sonia and McRae, Allan F and Chen, Brian H and Colicino, Elena and Harris, Sarah E and Gibson, Jude and Henders, Anjali K and Redmond, Paul and Cox, Simon R and others},
  journal={Genome Biology},
  volume={16},
  number={1},
  pages={25},
  year={2015}
}

@article{chen2016dna,
  title={DNA methylation-based measures of biological age: meta-analysis predicting time to death},
  author={Chen, Brian H and Marioni, Riccardo E and Colicino, Elena and Peters, Marjolein J and Ward-Caviness, Cavin K and Tsai, Pei-Chien and Roetker, Nicholas S and Just, Allan C and Demerath, Ellen W and Guan, Weihua and others},
  journal={Aging (Albany NY)},
  volume={8},
  number={9},
  pages={1844--1865},
  year={2016}
}

@article{waziry2023effect,
  title={Effect of long-term caloric restriction on DNA methylation measures of biological aging in healthy adults from the CALERIE trial},
  author={Waziry, Reem and Ryan, CP and Corcoran, DL and Huffman, KM and Kobor, MS and Kothari, M and Graf, GH and Kraus, VB and Kraus, WE and Lin, DTS and others},
  journal={Nature Aging},
  volume={3},
  number={3},
  pages={248--257},
  year={2023},
  publisher={Nature Publishing Group US, New York}
}
\bibliographystyle{sciencemag}

%%%%%%%%%%%%%%%% ACKNOWLEDGEMENTS %%%%%%%%%%%%%%%

\section*{Acknowledgments}
We thank C.~Giuffr\`e for excellent research assistance and M.~Rosenberg for sharing valuable insights from her master's thesis. We also thank T.~Galama, P.~Turley, L.~Raffington, N.~Rietveld, R.~Dias~Pereira, P.~Hufe, H.~van~Kippersluis, and participants at the 2025 Integrating Genetics and Social Science meeting for helpful comments. Claude (Anthropic) was used to help edit the main text and to clean analysis code written to the authors' specifications; the authors reviewed all text and code and take full responsibility for them.
\paragraph*{Funding:} De Cao and Martin-Bassols were funded by the Italian Ministry of Universities and Research (MUR) through PRIN 2022 -- PNRR (CUP: J53D23015110001; PI: De Cao). Biroli acknowledges additional funding from the MUR through the Italian Science Fund (Fondo Italiano per la Scienza, FIS~3), project NANLIFE (grant FIS-2024-00981; CUP: J53C25002450001). De Cao acknowledges additional funding from the European Union through the European Research Council (ERC, HARSH, grant agreement 101170376). The views expressed are those of the authors and do not necessarily reflect those of the European Union, MSCA Horizon Europe, or ESSGN. Neither the European Union, nor the granting authority or ESSGN can be held responsible for them.
\paragraph*{Author contributions:} Conceptualization: N.M.-B., L.L.S., E.D.C., P.B. Methodology: N.M.-B., L.L.S., E.D.C., P.B. Software: N.M.-B. Formal analysis: N.M.-B. Funding acquisition: E.D.C., P.B. Writing -- original draft: N.M.-B., L.L.S., E.D.C., P.B. Writing -- review \& editing: N.M.-B., L.L.S., E.D.C., P.B.
\paragraph*{Competing interests:} There are no competing interests to declare.
\paragraph*{Data and materials availability:} This study uses restricted-use data from the Future of Families and Child Wellbeing Study (FFCWS), including derived epigenetic clock measures, which cannot be shared by the authors; researchers can obtain them by application to FFCWS (Princeton University). The CPS March supplement files are publicly available. State--year--age Medicaid/CHIP eligibility thresholds are from Thompson~\cite{thompson2017long}. All code needed to reproduce the analyses will be archived in a permanent public repository prior to publication and cited here. This study did not generate new materials.

%%%%%%%%%%%%%%%% SUPPLEMENT LIST %%%%%%%%%%%%%%%

\subsection*{Supplementary materials}
Materials and Methods\\
Supplementary Text\\
Figs. S1 to S8\\
Tables S1 to S10%\\
%References \textit{(54-\arabic{enumiv})}

%%%%%%%%%%%%%%%% END OF MAIN TEXT %%%%%%%%%%%%%%%

\newpage

%%%%%%%%%%%%%%%% START OF SUPPLEMENT %%%%%%%%%%%%%%%

% Figures, tables, equations and pages in the supplement are numbered S1, S2 etc.
\renewcommand{\thefigure}{S\arabic{figure}}
\renewcommand{\thetable}{S\arabic{table}}
\renewcommand{\theequation}{S\arabic{equation}}
\renewcommand{\thepage}{S\arabic{page}}
\setcounter{figure}{0}
\setcounter{table}{0}
\setcounter{equation}{0}
\setcounter{page}{1} % not 0 as \newpage already started a supplementary page
% References continue the numbering from the main text.

%%%%%%%%%%%%%%%% SUPPLEMENT TITLE PAGE %%%%%%%%%%%%%%%

\begin{center}
\section*{Supplementary Materials for\\ \scititle}

Nicolau~Martin-Bassols$^{\S}$,
Lauren~Schmitz$^{\S}$,
Elisabetta~De~Cao$^{\ast}$,
Pietro~Biroli$^{\dagger}$\\ % we're not in a \author{} environment this time, so use \\ for a new line
\small$^\ast$Corresponding author. Email: elisabetta.decao@unibo.it\\
\small$^\S$Shared first author. $^\dagger$Last author.
\end{center}

\subsubsection*{This PDF file includes:}
Materials and Methods\\
Supplementary Text\\
Figures S1 to S8\\
Tables S1 to S10 %\\
%References
\newpage

%%%%%%%%%%%%%%%% MATERIALS AND METHODS %%%%%%%%%%%%%%%

\subsection*{Materials and Methods}
    
\subsubsection*{HEALTH INSURANCE POLICIES}

\paragraph*{Medicaid}

Medicaid was created by Title XIX of the Social Security Act of 1965 as a joint federal--state program offering health insurance coverage to low-income families, elderly adults, and individuals with disabilities. It operates under a shared financing structure: the federal government reimburses each state a share of its Medicaid expenditures---the Federal Medical Assistance Percentage (FMAP)---which ranges between roughly 50 and 83 percent depending on a state's per capita income. In exchange, states must comply with a set of federal minimum standards governing eligibility, covered services, and program administration, but retain substantial discretion over the precise parameters of their programs.

In its original form, Medicaid was restricted primarily to recipients of cash welfare assistance (AFDC), tying eligibility to categorical and income-based criteria that left many low-income children uninsured. Beginning in the mid-1980s, a sequence of federal statutes progressively delinked Medicaid eligibility from welfare receipt and extended coverage to broader populations of children and pregnant women. The Omnibus Budget Reconciliation Acts (OBRA) of 1986, 1989, and 1990 mandated that states cover pregnant women and young children up to successively higher thresholds of the Federal Poverty Line (FPL), while simultaneously allowing states to extend coverage further at their discretion. These expansions substantially increased Medicaid's generosity for children and generated the cross-state and cross-cohort variation in eligibility that subsequent research---beginning with Currie and Gruber~\cite{currie1996saving}---has exploited to identify causal effects of public insurance.

\paragraph*{The Children's Health Insurance Program (CHIP)}

Despite the Medicaid expansions of the 1980s and 1990s, a substantial share of American children remained uninsured at the turn of the twenty-first century---many living in families whose incomes exceeded state Medicaid thresholds but fell short of what was needed to afford private coverage. The Children's Health Insurance Program was created by the Balanced Budget Act of 1997 (Title XXI of the Social Security Act) to close this gap. CHIP was designed as a federal--state matching grant program targeted specifically at uninsured children in families with incomes above Medicaid eligibility thresholds, and was structured with greater state flexibility than Medicaid \cite{gruber2008crowd}.

States were given three options for implementing CHIP. First, they could expand their Medicaid programs to cover additional children (a ``Medicaid-expansion'' CHIP), in which case CHIP enrollees received the standard Medicaid benefit package, including the Early and Periodic Screening, Diagnostic and Treatment (EPSDT) services---federally mandated preventive, screening, diagnostic, and medically necessary treatment services for children.%---and were subject to Medicaid's administrative rules. 
Second, states could create a separate, stand-alone CHIP program with its own benefit design, provider network, and cost-sharing rules, subject to federal minimum standards. Third, states could combine the two approaches, using a Medicaid expansion for lower-income children and a separate program for those at higher income levels. As of the mid-2010s, roughly one-third of states operated Medicaid-expansion CHIPs, one-third operated separate programs, and one-third used combination designs.

CHIP has been reauthorized several times, most notably through the Children's Health Insurance Program Reauthorization Act (CHIPRA) of 2009, which further expanded eligibility, strengthened outreach and enrollment requirements, and---relevant to cross-state benefit variation---made dental coverage a mandatory component of all CHIP programs, including separate-state designs. The Affordable Care Act (ACA), enacted in 2010, required states to maintain their 2010 Medicaid and CHIP eligibility levels for children through 2019, standardized income-counting rules across Medicaid and CHIP using Modified Adjusted Gross Income (MAGI) beginning in 2014, streamlined enrollment, and raised CHIP's enhanced federal matching rate by 23 percentage points from 2016 to 2019. Together, Medicaid and CHIP cover roughly half of all U.S. children: as of 2025, approximately 37 million children were enrolled across the two programs \cite{CMS}.

%LS Note: my above edits to the paragraph were suggested by Claude as being more accurate re: changes to the law (I didn't verify this myself). It also offered this suggestion in case this is helpful/relevant for us to mention:"If your simulated-eligibility measure uses state thresholds after 2014, MAGI also changed how thresholds are defined (states converted their thresholds to MAGI-equivalent levels). It's worth a sentence in Materials and Methods noting how your eligibility rules handle the conversion, if the Thompson (2017) data or your own coding accounts for it."

\paragraph*{Cross-State Heterogeneity and Implications for Identification}

Two features of the Medicaid--CHIP system are particularly relevant for our empirical strategy. First, eligibility thresholds---expressed as a percentage of the FPL and varying by age group---differ substantially across states and have evolved idiosyncratically over time. As documented in Fig.~\ref{fig:maps_eligibility}(a), thresholds ranged from 133\% to 350\% of FPL in 1998, and from 175\% to 405\% in 2018. This cross-state, cross-cohort, and cross-age variation in legislated eligibility rules forms the basis of our simulated instrument.

Second, although benefit packages for children are more standardized than for adults---owing to EPSDT under Medicaid-expansion designs and federal minimum standards under CHIPRA---meaningful heterogeneity remains. Separate-state CHIP programs differ in the scope of covered services, cost-sharing structures, and managed-care arrangements. Provider reimbursement rates also vary considerably across states, with implications for de facto access even when nominal benefits are similar. These sources of heterogeneity mean that our instrument captures a bundle: exogenous variation in eligibility combined with each state's benefit and access environment. The estimated local average treatment effect should therefore be interpreted as the causal impact of expanded coverage under the prevailing policy environment, rather than the effect of a single, uniform insurance contract.
  
\subsubsection*{DNA METHYLATION AND EPIGENETIC CLOCKS} 

%LS note: This looked good Nico but I wanted to fix a few things: 1) Epigenetics and epigenetic age were conflated, 2) PedBE and Skin Blood were under second gen clocks but they both were trained on chronological age, 3) second generation clocks were trained on phenotypic age (PhenoAge) or time to death (GrimAge), 4) second gen clocks were described as capturing physiological decline over time which is actually what PoAm and PACE do, 5) I added the third generation term for PoAm and PACE, 6) I added accurate CpG numbers for each clock, 7) GrimAge and PhenoAge are two stage models, 8) I fixed the equation to apply to all clocks and clarified what the beta values capture.

Epigenetic marks regulate gene activity without altering the underlying DNA sequence. The most widely studied epigenetic modification is DNA methylation (DNAm), the addition of a methyl group to a cytosine nucleotide, which in humans occurs primarily at cytosine-phosphate-guanine (CpG) sites. DNAm regulates transcription without changing the DNA sequence by, for example, recruiting proteins involved in gene repression or by inhibiting the binding of transcriptional machinery to the DNA. DNAm is maintained through cell division and is stable in the short term. Over longer periods, however, methylation at many CpG sites shifts with age, with some sites gaining and others losing methylation, and in response to genetic and environmental influences. Epigenetic clocks exploit these patterns by using algorithms that combine DNAm at selected CpG sites to estimate biological age or the pace of biological aging \cite{horvath2018dna}.

First generation clocks were trained to predict chronological age. Horvath's multi-tissue clock (353 CpGs) and Hannum's blood-based clock (71 CpGs) estimate age with relatively high accuracy \cite{horvath2013dna, hannum2013genome}, and the deviation between predicted epigenetic age and chronological age (known as epigenetic age acceleration) modestly predicts all-cause mortality and traditional risk factors \cite{marioni2015dna,chen2016dna}. Clocks tailored to particular tissues or developmental stages, such as the Skin \& Blood clock \cite{horvath2018epigenetic} and the pediatric buccal PedBE clock \cite{mcewen2020pedbe}, are also trained on chronological age. Because their training target is chronological age rather than health, first-generation clocks tend to be only weakly associated with social and environmental exposures.

Second-generation clocks were trained on phenotypic indicators of health and mortality, typically in two stages.For PhenoAge, a clinical measure of ``phenotypic age'' was first derived from chronological age and nine blood biomarkers to predict mortality, and DNAm was then used to predict this phenotypic age \cite{levine2018epigenetic}. The PhenoAge clock has 513 CpG sites. GrimAge extended this approach: DNAm surrogates were first trained for smoking pack-years and plasma proteins related to inflammation, immune function, and cardiometabolic and kidney function, and these surrogates were then combined to predict time to death, expressed in units of years \cite{lu2019grimage}. GrimAge has 1,030 CpG sites and is among the strongest DNAm predictors of morbidity and mortality. We use its principal-component version, PCGrimAge, which estimates the clock from principal components of DNAm across many CpGs, reducing technical noise and improving reliability \cite{higgins2022pcclocks}.

Third-generation measures were trained on longitudinal change. DunedinPoAm and its successor DunedinPACE were developed in the Dunedin Study using the change in age-associated biomarkers over time among individuals who are the same chronological age \cite{belsky2020quantification,belsky2022dunedinpace}. For DunedinPACE, 19 biomarkers of cardiovascular, metabolic, renal, immune, dental, and pulmonary function were measured at ages 26, 32, 38, and 45. Growth models estimated each participant's rate of change in each biomarker, and these rates were combined into a composite ``Pace of Aging,'' scaled so that 1 corresponds to the cohort-average rate of one year of biological aging per calendar year. Elastic-net regression was then used to predict Pace of Aging from blood DNAm measured at age 45, restricting candidate CpGs to probes with high technical reliability; the resulting algorithm includes 173 CpGs. DunedinPoAm, an earlier version, was trained on 18 biomarkers across three waves of follow-up (ages 26 to 38). Whereas GrimAge summarizes accumulated mortality risk, DunedinPACE is designed to measure the current pace of aging; the two therefore capture complementary dimensions of biological aging.

Nearly all epigenetic clocks are estimated with penalized regression, typically elastic net, which selects a weighted combination of predictors from high-dimensional DNAm data. In its simplest form, 

\[
\widehat{Y} = \beta_0 + \sum_{i=1}^{k} w_i \cdot \text{DNAm}_i,
\]

where $\text{DNAm}_i$ is the methylation beta value at CpG site $i$, or the proportion of DNA copies in the sample that are methylated at that site, ranging from 0 to 1, $w_i$ are estimated weights, and $\widehat{Y}$ is the training target: chronological age, a mortality-based age, or a pace of aging. Clocks differ in their predictors as well as their targets: GrimAge combines DNAm surrogates in a mortality model, and PC clocks use principal components rather than individual CpGs. 

\subsubsection*{DATA}

\paragraph*{Future of Families and Child Wellbeing Study (FFCWS)}

The primary dataset used in this study is the Future of Families and Child Wellbeing Study (FFCWS), a longitudinal birth-cohort following approximately 4{,}700 children born between 1998 and 2000 in 20 large U.S. cities \cite{reichman2001fragile}. The timing of the cohort coincides closely with the 1997 introduction of CHIP and subsequent Medicaid/CHIP expansions, positioning the sample to capture variation in eligibility generosity from birth through adolescence. Furthermore, families were recruited in hospitals shortly after delivery, and the sampling frame deliberately oversampled births to unmarried parents. Because non-marital births in urban areas are disproportionately concentrated among low-income families with unstable living arrangements and limited access to private health insurance, the FFCWS oversamples precisely the marginal population most likely to be responsive to public insurance eligibility changes, further reinforcing its suitability for studying the effects of Medicaid/CHIP eligibility on early-life circumstances and long-term biological outcomes.

Families in FFCWS have been interviewed repeatedly from birth through adolescence and early adulthood. Core survey waves were fielded at birth (Baseline) and at the Year 1, 3, 5, 9, and 15 follow-ups, named after the child's approximate age, with an additional major follow-up (Year 22) conducted around age 22. Across these waves, the study collects rich information on demographic characteristics, household income and material hardship, family structure, residential mobility, parental relationships, parenting practices, child health and development, and exposure to social programs. Both biological parents are interviewed when possible, and the primary caregiver is identified based on the proportion of time the child spends with each parent. Information concerning the child’s living situation, health, and economic environment is obtained primarily from the primary caregiver report \cite{reichman2001fragile}.

\paragraph*{Biospecimen collection, DNA methylation processing, and epigenetic clock calculation}

The FFCWS includes two major waves of biospecimen collection suitable for DNAm analysis. During the Year 9 in-home assessment, saliva samples were collected from focal children (and biological mothers when present) using Oragene Self-Collection Kits following standardized field protocols. Participants provided approximately 2 ml of saliva, with accessory sponge kits used when developmental or physical limitations prevented direct expectoration. Samples were sealed with preservative solution, packaged in biohazard bags, and shipped to Westat for processing. Saliva was collected again at the Year 15 wave using the same Oragene procedures, with additional mail-in kits used for adolescents who did not complete the home visit \cite{mclanahan2011future}.

Genomic DNA extracted from these biospecimens was subjected to bisulfite conversion using the EZ-96 DNA Methylation Kit (Zymo Research) and assayed on the Illumina Infinium HumanMethylation450K or MethylationEPIC arrays, processed at the Penn State Genome Sciences Core facility. Year 9 and Year 15 samples were run together and randomized across plates to minimize technical variation. Quality control followed FFCWS biomarker protocols, including removal of probes with poor detection values, low bead counts, or ENmix QC flags; exclusion of samples with abnormal bisulfite conversion metrics or mismatched methylation-predicted sex; and normalization using ENmix functions for dye-bias correction, background correction, and probe-type adjustment \cite{mclanahan2011future}. The resulting cleaned beta values permit the construction of validated epigenetic clocks and DNAmAge measures for childhood and adolescence.

The epigenetic clocks used in this study were calculated by FFCWS and provided as derived variables. The CpG-level data are not currently available to researchers, which limited our analyses to the clocks provided by the FFCWS.
%LS Note: I put this here and deleted the section below because it repeated a lot of info that's in the clock section above and I think this is all we need to say. I also think it's good to point out the the CpG level data aren't available to outside researchers so we don't get comments from researchers about doing more analysis at the CpG level, etc. 

\paragraph*{Cell-type proportion estimation}
%EDC: NEW
Saliva is a heterogeneous tissue composed of epithelial cells, fibroblasts, and immune cells, and variation in cellular composition can confound DNAm analyses. We controlled for estimated cell-type proportions summarized into three components (epithelial, fibroblast, and immune cell) derived from DNAm data using reference-based deconvolution methods \cite{qi2022cell}. These proportions should be interpreted as latent, DNAm-derived signatures rather than literal cell populations.

\paragraph*{Analytic sample construction}
%EDC: New
The full FFCWS cohort includes approximately 4{,}700 children. The analytic sample is restricted to children with (i)~non-missing epigenetic clock measures at the relevant age wave, (ii)~non-missing simulated eligibility data (requiring valid state-of-residence information), and (iii)~non-missing values for the remaining baseline control variables; missing race, gender, and year of birth (a handful of cases) are coded as a separate category so these children are retained. This yields 1{,}922 children at age 9 and 1{,}910 adolescents at age 15. Table~\ref{tab:desc} presents descriptive statistics for the analytic sample.

Mean ages at the two epigenetic collection waves closely match intended targets (9.01 and 15.03, respectively), though non-negligible dispersion exists (ranges: 8--11 at age 9; 14--18 at age 15). Gender composition is balanced ($\sim$49--50\% female across waves). The racial and ethnic composition reflects the urban, unmarried-parent sampling frame: approximately 46\% of children are Black and 27\% Hispanic, with the remainder non-Hispanic White, multi-racial, or other---a substantial overrepresentation of Black and Hispanic children relative to the U.S.\ general population. At baseline, FFCWS sampled births in cities across 15 states: California, Florida, Illinois, Indiana, Massachusetts, Maryland, Michigan, New Jersey, New York, Ohio, Pennsylvania, Tennessee, Texas, Virginia, and Wisconsin. Despite residential mobility, the geographic distribution at the time of epigenetic measurement remains highly consistent with these initial locations, with the largest shares in Texas (16\%) and California (12\%), followed by Virginia and Indiana ($\sim$9\% each), Michigan (8--9\%), and Pennsylvania (8\%).

%Table~\ref{tab:desc} presents basic demographics. Mean ages at the two epigenetic collection waves closely match intended targets (9.01 and 15.03, respectively), though non-negligible dispersion exists (ranges: 8--11 at age 9; 14--18 at age 15). Gender composition is balanced ($\sim$49--50\% female across waves). The racial and ethnic composition reflects the urban, unmarried-parent sampling frame: approximately 46\% of children are Black and 27\% Hispanic, with the remainder non-Hispanic White, multi-racial, or other---a substantial overrepresentation of Black and Hispanic children relative to the U.S. general population. Because these groups are also disproportionately reliant on Medicaid/CHIP coverage, this composition further concentrates the sample on the population most responsive to public insurance eligibility changes. At baseline, FFCWS sampled births in cities across 15 states: California, Florida, Illinois, Indiana, Massachusetts, Maryland, Michigan, New Jersey, New York, Ohio, Pennsylvania, Tennessee, Texas, Virginia, and Wisconsin. Despite residential mobility, the geographic distribution at the time of epigenetic measurement remains highly consistent with these initial locations, with the largest shares in Texas (16\%) and California (12\%), followed by Virginia and Indiana ($\sim$9\% each), Michigan (8--9\%), and Pennsylvania (8\%). Most remaining states account for only small sample shares, indicating limited geographic dispersion at the time epigenetic clocks were measured.

\paragraph*{Current Population Survey}    

The second dataset used is the Current Population Survey (CPS), a long-standing monthly household survey administered jointly by the U.S. Census Bureau and the Bureau of Labor Statistics. The CPS is the primary source of U.S. labor force statistics and has been fielded consistently since the 1940s, providing a nationally representative sample of roughly 60,000 households each month. In addition to its core labor market questions, the CPS regularly includes supplemental topical modules that vary across months and years \cite{polivka1996data}.

One of the most widely used supplements is the Annual Social and Economic Supplement (ASEC)—commonly referred to as the March CPS. The ASEC collects rich information on household and family composition, detailed income components, earnings, transfer program participation, educational attainment, and health insurance coverage. Importantly for this study, the ASEC also contains the variables required to construct household poverty status, since it provides comprehensive pre-tax money income measures and the demographic information needed to apply official poverty thresholds. These features make the CPS—particularly the March supplement—valuable for constructing instruments that rely on income, poverty classifications, or demographic eligibility rules \cite{currie1996health}.

\paragraph*{CHIP/Medicaid Eligibility Data}        

For the post-1997 period, eligibility thresholds come from Thompson~\cite{thompson2017long} state--year--age dataset, which is constructed using the National Longitudinal Survey of Youth – Children and Young Adults (NLSY-CYA). Thompson~\cite{thompson2017long} first creates annual income-to-needs ratios for each child’s household by aggregating the relevant income components reported in the NLSY-CYA and comparing them to federal poverty guidelines from the Social Security Administration’s \textit{Annual Statistical Supplement to the Social Security Bulletin, 2012} \cite{ssa2013supplement}. He then assigns eligibility by matching these income-to-needs ratios to state-, year-, and age-specific income cutoffs. These cutoffs are compiled from state administrative eligibility rules and correspond to the highest income limit available for the child’s age group in each state-year, reflecting both Medicaid expansions and any state programs created or expanded with CHIP funds. The resulting state–year–age thresholds form the basis of the eligibility dataset used in our analysis.

\subsubsection*{METHODOLOGY}\label{sec:methodology}

Our empirical analysis proceeds in two complementary steps. We begin with an associational framework that links cumulative Medicaid/CHIP eligibility to children's epigenetic aging using a conventional Ordinary Least Square (OLS) specification. This approach is informative about raw correlations and provides a useful descriptive benchmark, but it is unlikely to recover a causal effect given the endogenous nature of eligibility determination: poorer and less-healthy children are more likely to be eligible for Medicaid/CHIP. We therefore turn to a causal identification strategy based on an instrumental-variables (IV) design that leverages simulated policy-driven variation in Medicaid/CHIP generosity across states and birth cohorts.

\paragraph*{Ordinary Least Squares specification}

We constructed individual public health insurance eligibility for all children in the FFCWS with non-missing financial and household composition information. In each survey wave, we aggregated the relevant components of family income, converted this total into an income-to-needs ratio using the federal poverty thresholds, and compared that ratio to the Medicaid/CHIP income thresholds corresponding to the child's age, state, and survey year as reported in Thompson~\cite{thompson2017long}. A child was classified as eligible whenever the household's income-to-needs ratio did not exceed the applicable cutoff. We then formed a cumulative exposure measure by summing the number of waves in which the child qualified. %NOT NEEDED Our naïve empirical model related child health to this cumulative eligibility measure using the specification below.

We estimated separate cross-sectional models for epigenetic aging at ages $t \in \{9,15\}$ using
\begin{equation}
\text{EpiClock}_i^{t} = \theta_0^{t} + \theta_1^{t}\, \text{Elig}_i^{t} + \theta_2^{t} Z_i^{t} + \xi_i^{t},
\label{eq:ols}
\end{equation}
%EDC: NEW
where $\text{EpiClock}_i^{t}$ denotes the standardized epigenetic clock outcome for child $i$ measured at age $t \in \{9,15\}$, 
and $\text{Elig}_i^{t}$ measures the number of survey waves up to age $t$ in which the child was eligible for Medicaid or CHIP.  The vector of individual controls, $Z_i^{t}$, includes indicators for the child’s chronological age in months at outcome measurement, year of birth, state of residency, gender, race, as well as a continuous age-by-gender interaction. We also include batch indicators to absorb laboratory processing variation, as well as an indicator for whether methylation was processed on the Illumina EPIC versus 450K platform. Finally, we adjust for estimated cell-type proportions, summarized into three components (epithelial, fibroblast, and immune cells), because variation in cellular composition shapes DNAm profiles in saliva \cite{qi2022cell}. We analyze epigenetic measures with adjustment for cell composition primarily to improve precision. This aligns with other saliva research in children, where associations with child developmental outcomes and socioeconomic status were evident only after adjusting for cell composition \cite{raffington2026Effects, raffington2021socioeconomic, willems2026social}. 

The coefficient $\theta_1^{t}$ represents the association, at age $t$, between one additional wave of Medicaid or CHIP eligibility over childhood and the epigenetic aging outcome. Nevertheless, this OLS strategy is unlikely to identify a causal effect for three reasons. First, omitted variable bias: children who are eligible for Medicaid or CHIP may differ systematically from those who are not in unobservable ways (e.g., parental health, stress, unmeasured socioeconomic resources). Second, reverse causality: adverse health shocks may reduce household earnings, mechanically increasing eligibility. Third, measurement error: eligibility is constructed from self-reported income, and classical measurement error attenuates the estimated coefficient toward zero. 
Together, these concerns provide strong motivation for an instrumental-variables approach.

\paragraph*{Instrumental Variables approach}

To improve upon the inherent correlational nature of the OLS specification, we constructed a simulated eligibility instrument following the policy-based approach introduced by Currie and Gruber~\cite{currie1996saving} and employed extensively in later work on Medicaid expansions \cite{east2023multigenerational, brown2020long}. 
The core idea is to isolate the quasi-exogenous variation in a child's eligibility that is driven purely by state-year policy rules---rather than by family income, household composition, or other endogenous determinants---by applying each state's Medicaid/CHIP thresholds to a fixed national reference population of children.

Using the March CPS files from 1998--2018, we constructed, for each state and year, a national reference population consisting of children of the relevant ages residing in all \emph{other} states. We then applied the Medicaid/CHIP income thresholds reported in Thompson~\cite{thompson2017long} for the focal age-state-year to this out-of-state population and computed the share of children whose income-to-needs ratios would have qualified under those rules. Excluding the state's own children from the reference population ensures that the instrument carries no information about local household circumstances or economic conditions. Because the underlying population is held constant across all state--year cells, any variation in the resulting eligibility rate reflects only differences in legislated generosity \cite{currie1996saving, gruber2008crowd, brown2020long}. To parallel our measure of cumulative individual eligibility, we then constructed a cumulative simulated eligibility measure by summing the simulated eligibility rates over the relevant waves, yielding $\text{simElig}_i^{t}$ for each analysis age $t \in \{9, 15\}$.

We estimated the first-stage relationship between cumulative individual eligibility and the simulated instrument:
\begin{equation}
\text{Elig}_i^{t} = \lambda_0^{t} + \lambda_1^{t}\, \text{simElig}_i^{t} + \lambda_2^{t} Z_i^{t} + \nu_i^{t}.
\label{eq:firststage}
\end{equation}
Instrumenting individual eligibility with its fitted values from the first stage yields the second-stage specification:
\begin{equation}
\text{EpiClock}_i^{t} = \theta_0^{t} + \theta_1^{t}\, \widehat{\text{Elig}}_i^{t} + \theta_2^{t} Z_i^{t} + \xi_i^{t}.
\label{eq:secondstage}
\end{equation}

The vector of controls $Z_i^{t}$ mirrors that in the OLS model. The first-stage coefficient $\lambda_1^{t}$ measures how strongly individual eligibility responds to policy-driven variation in simulated eligibility. 
The second-stage parameter $\theta_1^{t}$ captures a Local Average Treatment Effect (LATE): the causal effect of an additional wave of Medicaid/CHIP eligibility on epigenetic aging for the ``complier’’ group in the FFCWS sample---children whose eligibility status changes in response to policy-driven differences across states and years \cite{angrist2009mostly}. %PB I am not sure that with a contrinuous instrument we can talk about LATE, but it's OK, I think it helps the interpretation

Given the careful construction of the instrument following the state-of-the-art literature,  our estimation plausibly satisfies the core requirements for a valid IV estimation. \textit{Relevance} is confirmed empirically by large first-stage coefficients and strong F-statistics (Table~\ref{tab:firststage}). \textit{Exogeneity} is a reasonable assumption in our setting since the instrument holds the reference population constant and varies only legislated thresholds, absorbing no information about a child’s own family circumstances, local labor market conditions, or unobserved parental characteristics \cite{currie1996saving, gruber2008crowd}.

An important limitation is that our measure captures cumulative eligibility over an individual’s lifetime, rather than eligibility at specific ages. In principle, this could be addressed by exploiting variation in state generosity at different ages. In practice, however, eligibility measures at different ages are extremely multicollinear (Table~\ref{tab:corr}), so it is not feasible to include all age-specific measures in the same model or to interpret them separately. Most individuals in the FFCWS were born after the implementation of CHIP, with only Texas having a substantial number of individuals born before implementation (102 observations; Table~\ref{tab:pre_post_birth}).

\paragraph*{Statistical inference}

Because the FFCWS sample spans only 35 states (Table~\ref{tab:desc}), and several state cells have low response rates, conventional state-level clustered standard errors may be unreliable. We therefore report state-clustered wild-bootstrap $p$-values based on 1{,}000 resampling iterations throughout, following the recommendation of Cameron et al.~\cite{cameron2008bootstrap} for settings with a moderate number of clusters. All models are estimated using two-stage least squares (2SLS).

\paragraph*{Mediation analysis}

\begin{figure}[H]
    \centering
    \includegraphics[height=0.72\textheight]{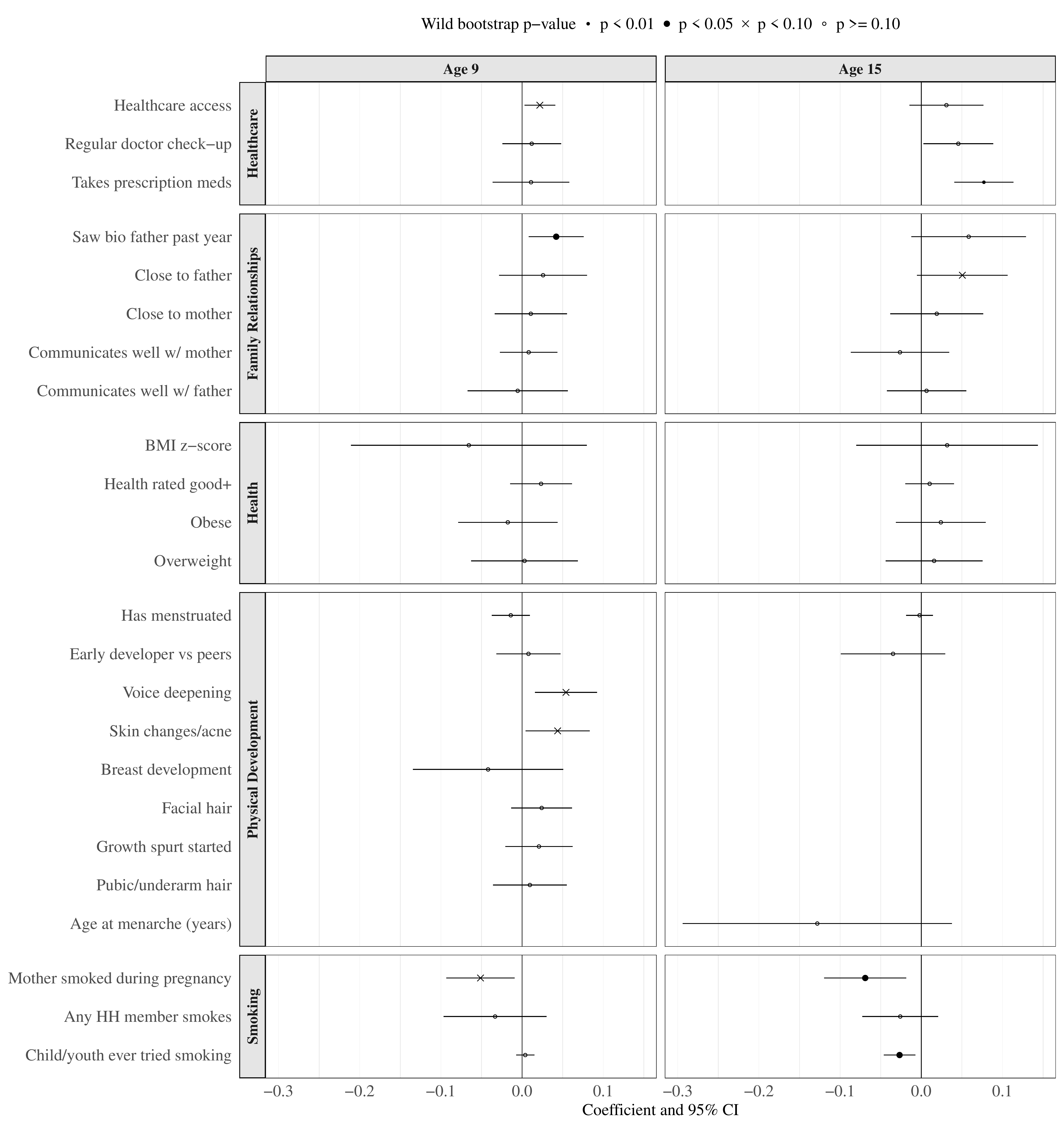}
    \caption{IV estimates of Medicaid/CHIP eligibility on candidate mediators.}
    \label{fig:channels_app}
    \justifying
    \footnotesize{Notes: Each row reports the IV coefficient from a
    separate regression of the candidate mediator on predicted
    cumulative Medicaid/CHIP eligibility, using the same
    specification and instrument as the main results. Panels show
    results for ages~9 (left) and 15 (right); boxes group mediator
    domains. Number of observations limited by non-missing outcome
    variables; details in Tables~\ref{tab:desc_controls_9}
    and~\ref{tab:desc_controls_15}. Sources: FFCWS, CPS, and
    Thompson~\cite{thompson2017long}.}
\end{figure}

To investigate the channels through which Medicaid/CHIP eligibility slows epigenetic aging, we follow the mediation literature \cite{IMAI2011,vanderweele2016Mediation,nguyen2021Clarifying} and augment the baseline IV specification with five blocks of candidate mediators, included as additional controls in the IV estimation one at a time and then jointly: \textit{smoking}, \textit{healthcare utilization}, \textit{family relationships}, \textit{health}, and \textit{physical development}. The variables included in each block are listed in Tables~\ref{tab:desc_controls_9} and~\ref{tab:desc_controls_15}. Missing values are imputed to the mean within the estimation sample. We assess mediation by comparing the attenuation of the estimated PCGrimAge IV coefficient $\widehat{\theta_i^t}$ when each block is added as additional control $Z_i^t$. We further disaggregate the smoking block into its three components (maternal prenatal smoking, current household smoking, and the child’s own smoking) and re-estimate the IV specification using each smoking variable as an outcome to establish that eligibility directly reduces tobacco exposure. We caution the reader that such estimates should be interpreted with caution, as a way to statistically but not causally explain the total effect of Medicaid/CHIP eligibility on epigenetic aging \cite{nguyen2021Clarifying,Gelbach2016}. Results are presented in Fig.~\ref{fig:mediation} of the main text and Fig.~\ref{fig:channels_app}.

%%%%%%%%%%%%%%%%%%%%%%%%%%%%%%%%%%%%%%%%%%%%%%%%%%%%%%%%%%
%% SUPPLEMENTARY TEXT
%%%%%%%%%%%%%%%%%%%%%%%%%%%%%%%%%%%%%%%%%%%%%%%%%%%%%%%%%%

%%%%%%%%%%%%%%%% SUPPLEMENTARY TEXT %%%%%%%%%%%%%%%

\subsection*{Supplementary Text}

\subsubsection*{Robustness checks}

We conduct five sets of robustness checks to assess the sensitivity of the main findings.

\begin{figure}[H]
    \centering
    \includegraphics[height=0.4\textheight]{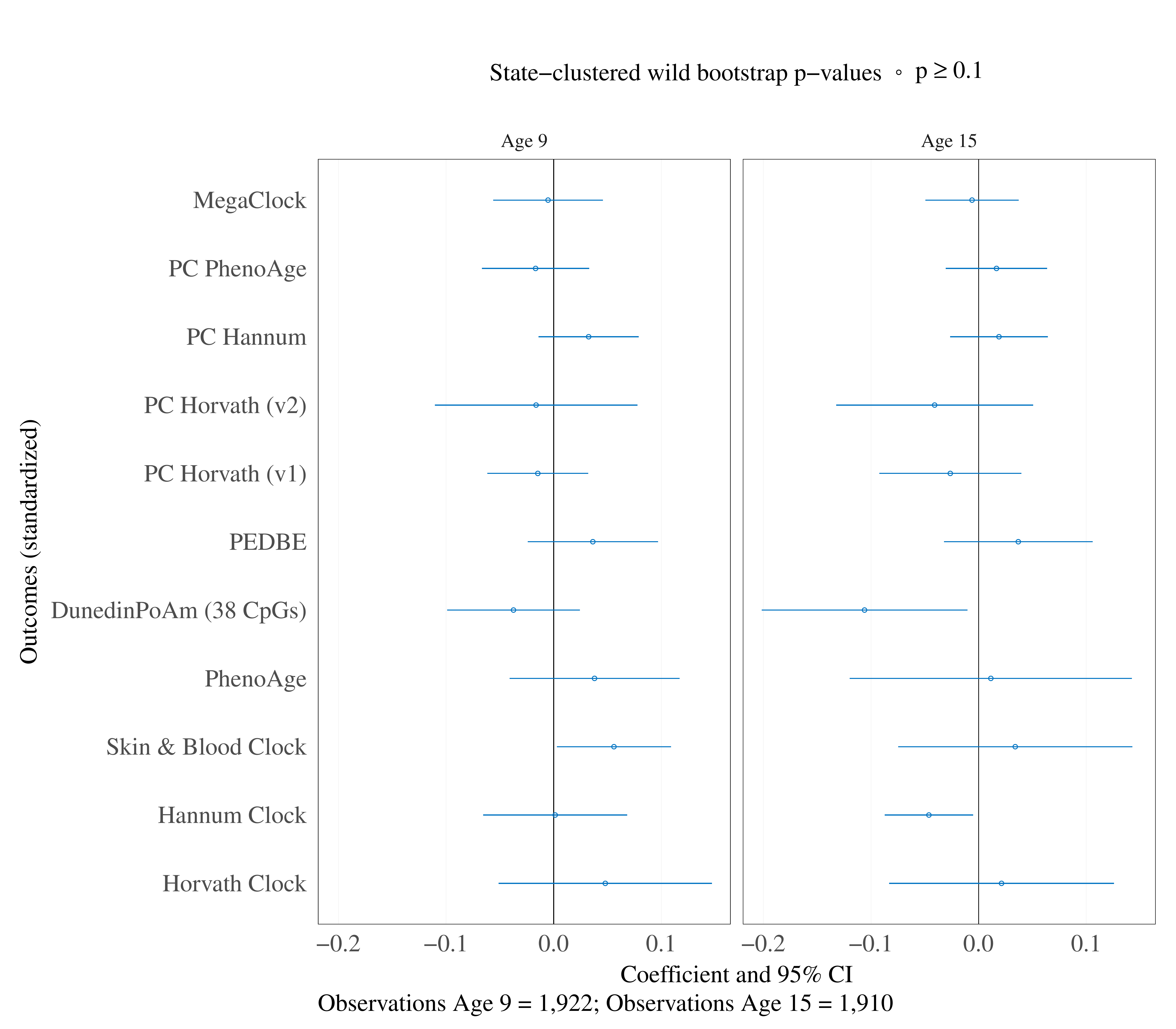}
    \caption{IV estimates of Medicaid/CHIP eligibility on all epigenetic clocks available in FFCWS.}
    \label{fig:all_clocks}
    \justifying
    \footnotesize{
Notes:
Outcome variables are all of the epigenetic clocks that have been pre-constructed by the FFCWS team. The Multi Epigenetic Age (MEGA) Clock is a latent index of all the available clocks, constructed following \cite{menta2025aggregating}.
Treatment is predicted cumulative eligibility, instrumented using simulated eligibility constructed as the cumulative fraction of children eligible for Medicaid/CHIP in a fixed national CPS sample by age, state, and year. 
Control variables include indicators for the child’s chronological age in months at outcome measurement, year of birth, state of residency, gender, race, methylation processing batch, and an indicator for methylation array platform (Illumina EPIC vs.\ 450K); a continuous age-in-months-by-gender interaction; and continuous measures of DNA-methylation-derived cell-type proportions (epithelial, fibroblast, and immune-cell components).
Confidence intervals are based on standard errors clustered at the state level.
$p$-values are obtained using a state-clustered wild bootstrap with 1{,}000 replications.
Sources: FFCWS, CPS, and Thompson~\cite{thompson2017long}.
    }
\end{figure}

\textit{Alternative epigenetic clocks.} We re-estimate the models across the full set of epigenetic clocks available in the FFCWS (Fig.~\ref{fig:all_clocks}). Most estimates are centered near zero, consistent with prior work \cite{schmitz2022utero, cheng2024accelerated}. Correcting for multiple testing with the Benjamini--Hochberg false-discovery-rate procedure \cite{benjamini1995controlling} across our two pre-specified clocks (PCGrimAge and DunedinPACE), the adjusted $p$-values for PCGrimAge are 0.010 at age 9 and 0.062 at age 15. Applying the correction across all 13 available clocks within each age group, a more conservative check, yields adjusted $p$-values for PCGrimAge of 0.065 at age 9 and 0.40 at age 15.

\begin{figure}[H]
    \centering
    \includegraphics[height=0.4\textheight]{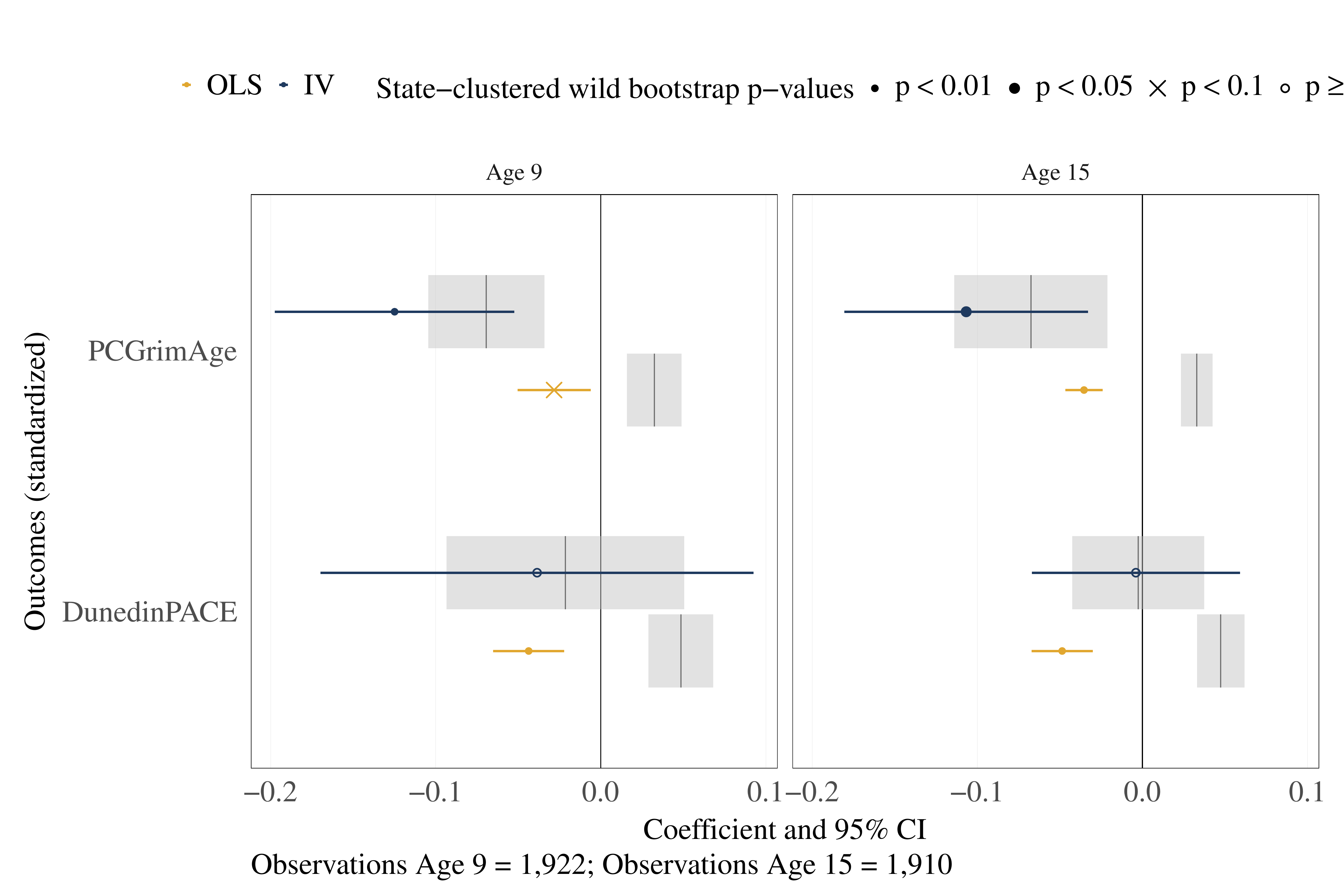}
    \caption{IV estimates using self-reported health insurance coverage as the endogenous treatment.}
    \label{fig:health_insurance}
    \justifying
    \footnotesize{
Notes:
In OLS specifications, treatment is observed cumulative self-reported health insurance coverage measured up to a given age. In IV specifications, the endogenous treatment is observed cumulative self-reported health insurance coverage, instrumented with simulated Medicaid/CHIP eligibility. The instrument is constructed as the cumulative fraction of children eligible for Medicaid/CHIP by age, state, and calendar year, computed from a fixed national CPS sample and therefore independent of individual characteristics and health trajectories. Baseline controls as in Fig.~\ref{fig:secondstage}, whose estimates and 95\% CIs are shown for reference as shaded grey bands and vertical lines.
Confidence intervals are based on standard errors clustered at the state level. $p$-values are obtained using a state-clustered wild bootstrap with 1{,}000 replications.
Sources: FFCWS, CPS, and Thompson~\cite{thompson2017long}.}
\end{figure}

\textit{Self-reported health insurance coverage.} Replacing observed Medicaid/CHIP eligibility with self-reported health insurance coverage (Fig.~\ref{fig:health_insurance}) nearly doubles the IV estimates for PCGrimAge---to 12.5 percent of a standard deviation at age 9 ($p = 0.008$) and 10.7 percent at age 15 ($p = 0.032$)---while estimates for DunedinPACE remain close to zero and statistically insignificant. We prefer the eligibility-based specification, as it directly captures the intention-to-treat (ITT) effect, which is typically more relevant for policymakers \cite{currie1996saving}.

\begin{figure}[H]
    \centering
    \includegraphics[height=0.4\textheight]{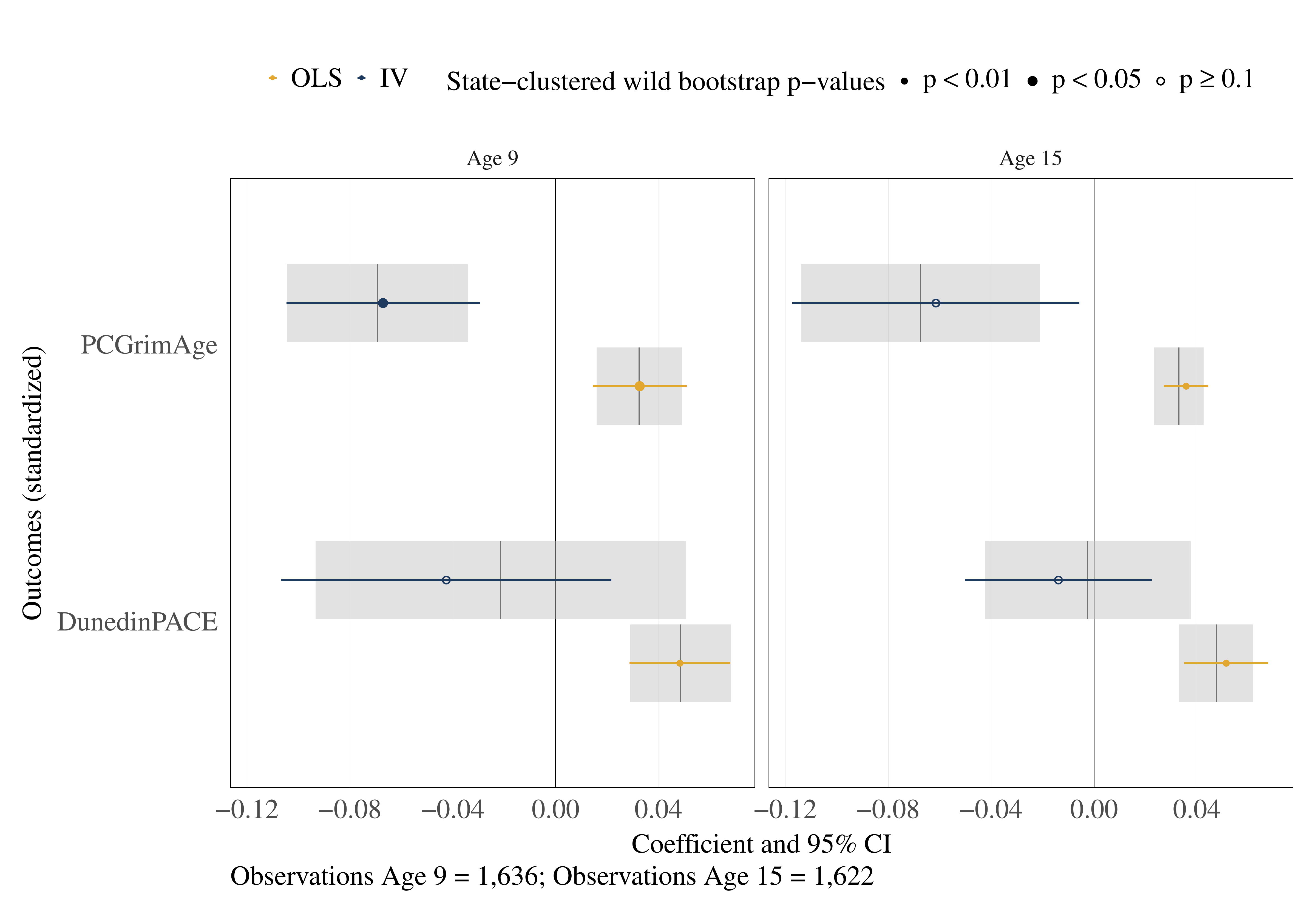}
    \caption{IV estimates excluding interstate movers.}
    \label{fig:secondstage_no_movers}
    \justifying
    \footnotesize{
Notes: Sample restricted to individuals reporting the same state of residence at birth and at the time of epigenetic measurement. Baseline controls as in Fig.~\ref{fig:secondstage}, whose estimates and 95\% CIs are shown for reference as shaded grey bands and vertical lines. Confidence intervals are based on standard errors clustered at the state level.
$p$-values are obtained using a state-clustered wild bootstrap with 1{,}000 replications. Sources: FFCWS, CPS, and Thompson~\cite{thompson2017long}.
    }
\end{figure}

\textit{Excluding movers.} Restricting the sample to non-movers---individuals reporting the same state of residence between birth and epigenetic measurements (Fig.~\ref{fig:secondstage_no_movers})---yields estimates very similar to the main results, with only a modest loss of precision due to the smaller sample size. This alleviates concerns that interstate migration in response to more generous eligibility rules threatens identification.

\textit{Excluding cell-type proportion controls.} Excluding cell-type proportion controls (Table~\ref{tab:first_stage_no_cell}; Fig.~\ref{fig:no_cell}) leaves the first stage essentially unchanged but reduces second-stage precision, as expected when omitting an important source of variation in epigenetic clocks that were constructed from DNAm patterns in saliva as opposed to whole blood or serum. Point estimates remain negative for both clocks at both ages, although only the age-15 PCGrimAge estimate retains statistical significance---and nearly doubles in magnitude to 12.8 percent of a standard deviation ($p = 0.020$)---while age-9 estimates become smaller and imprecise. Since saliva contains a mix of immune and epithelial cells and the epigenetic measures applied here were trained in blood (i.e., they are immune-cell based), we therefore prefer the specification that adjusts for cell-type proportions to gain precision. \cite{qi2022cell}. 

\begin{figure}[H]
    \centering
    \includegraphics[height=0.4\textheight]{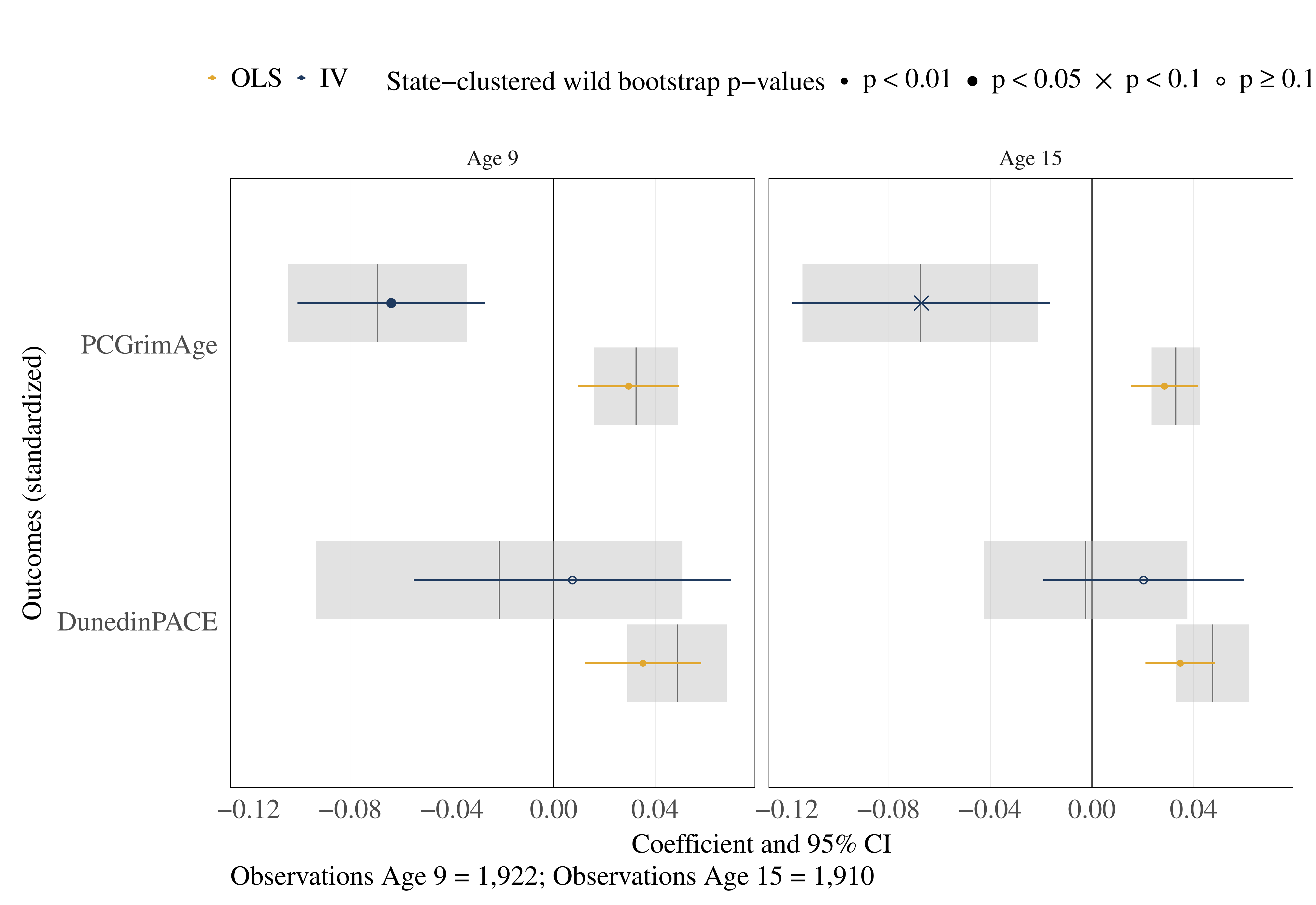}
    \caption{IV estimates controlling for polygenic indices (PGIs) and 20 ancestry-specific principal components.}
    \label{fig:pgis}
    \justifying
    \footnotesize{
Notes: Baseline controls as in Fig.~\ref{fig:secondstage}, augmented with polygenic indices for all available traits and 20 ancestry-specific principal components (96 additional controls); the baseline estimates and 95\% CIs are shown for reference as shaded grey bands and vertical lines.
Confidence intervals are based on standard errors clustered at the state level.
$p$-values are obtained using a state-clustered wild bootstrap with 1{,}000 replications.
Sources: FFCWS, CPS, and Thompson~\cite{thompson2017long}.
    }
\end{figure}

\textit{Polygenic indices and ancestry controls.} Despite evidence that DNAm and epigenetic age have genetic determinants \cite{akimova2021gene}, adding polygenic indices (PGIs) and ancestry principal components for all available traits---96 additional controls in total (Fig.~\ref{fig:pgis})---leaves estimates largely unchanged. 
This suggests that genetic confounding is unlikely to explain the observed associations.

\subsubsection*{Heterogeneity by race and gender}

\begin{figure}[H]
    \centering
    \includegraphics[height=0.4\textheight]{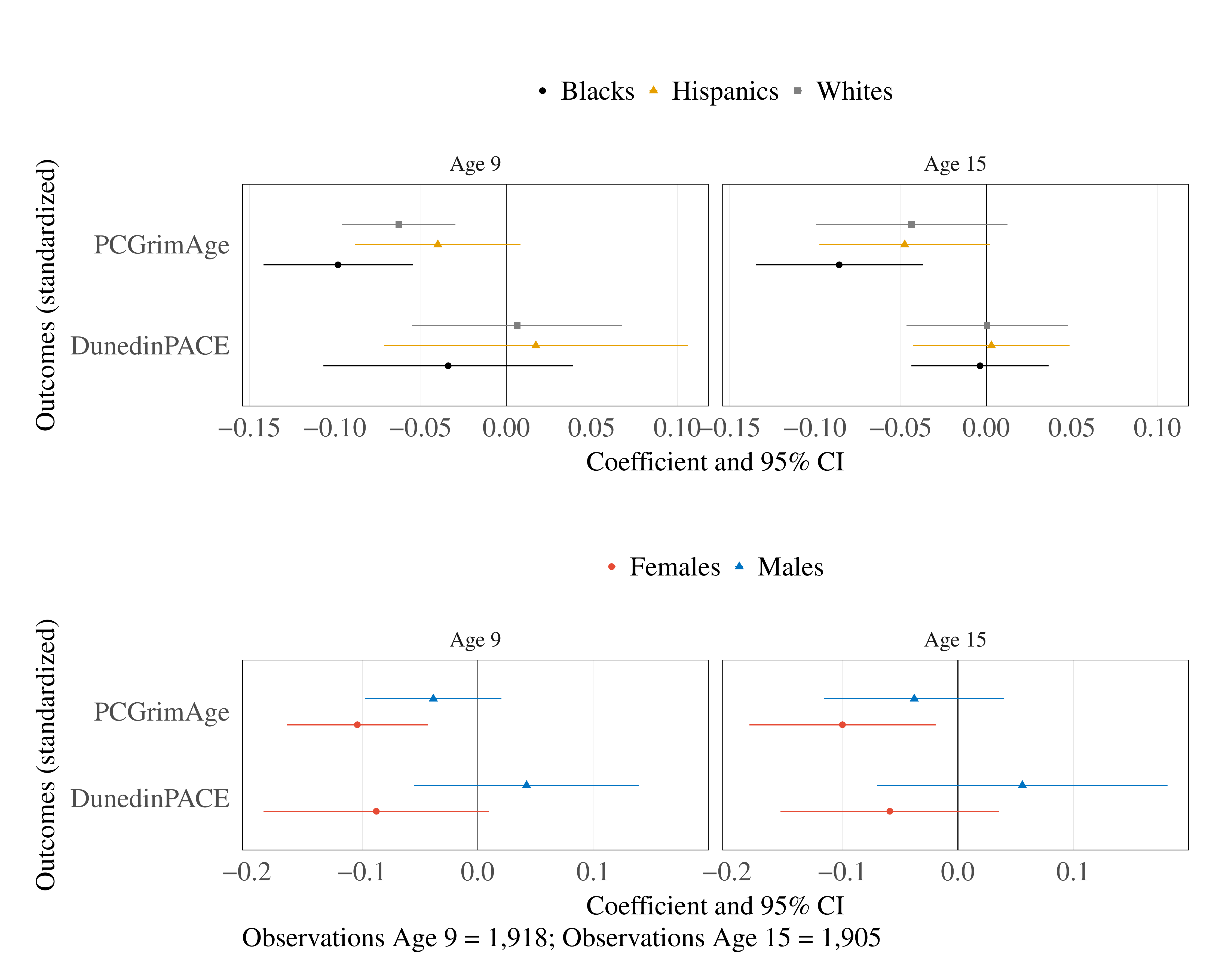}
    \caption{Heterogeneity in the effects of Medicaid/CHIP eligibility on epigenetic aging by race and gender (IV estimates).}
    \label{fig:hetero}
    \justifying
    \footnotesize{
Notes: Treatment follows the IV specification and is predicted cumulative eligibility, instrumented using simulated eligibility constructed as the cumulative fraction of children eligible for Medicaid/CHIP in a fixed national CPS sample by age, state, and year. 
Baseline controls as in Fig.~2 in the main text. 
Heterogeneous effects are calculated by interacting the eligibility variable with indicators for gender and race.
Confidence intervals are based on standard errors clustered at the state level. $p$-values are obtained using a state-clustered wild bootstrap with 1{,}000 replications. 
Sources: FFCWS, CPS, and Thompson~\cite{thompson2017long}.}
\end{figure}

In Fig.~\ref{fig:hetero}, we examine heterogeneous treatment effects by race and gender. We first re-estimate our models with interactions between treatment and indicators for self-identified Black, Hispanic, and White individuals. %PB only interacted with the treatment variable, or a fully intereacted model?
At both ages, results are strikingly similar across racial groups. This suggests, first, that different racial groups benefited from Medicaid/CHIP eligibility at similar rates, and second, that the resulting changes in methylation patterns following Medicaid/CHIP exposure were broadly similar across groups.

Second, we re-estimate the models by interacting the treatment variable with gender. Point estimates are larger for girls than for boys for both clocks at both ages, suggesting larger beneficial effects among females. However, formal tests of equality fail to reject the null of no gender differences (wild-bootstrap $p$-values of 0.138, 0.262, 0.323, and 0.369). Baseline differences in average clock levels are unlikely to explain this pattern: females have higher mean DunedinPACE values (0.02 vs.\ $-$0.01 at age 9; 0.13 vs.\ $-$0.12 at age 15), whereas males have higher mean GrimAge values (0.25 vs.\ $-$0.26 at age 9; 0.18 vs.\ $-$0.18 at age 15). Overall, the evidence for larger effects among females should be interpreted as suggestive, not conclusive.

%%%%%%%%%%%%%%%%%%%%%%%%%%%%%%%%%%%%%%%%%%%%%%%%%%%%%%%%%%
%% SUPPLEMENTARY FIGURES
%%%%%%%%%%%%%%%%%%%%%%%%%%%%%%%%%%%%%%%%%%%%%%%%%%%%%%%%%%

%%%%%%%%%%%%%%%% SUPPLEMENTARY FIGURES %%%%%%%%%%%%%%%

\begin{figure}[H]
\centering
\resizebox{\textwidth}{!}{%
\begin{tikzpicture}[
  font           = \footnotesize,
  node distance  = 7mm and 6mm,
  box/.style     = {rectangle, draw, rounded corners, align=center,
                    inner sep=5pt, minimum width=4.6cm, minimum height=12mm,
                    fill=white},
  top/.style     = {rectangle, draw, rounded corners, align=center,
                    inner sep=5pt, minimum width=6.0cm, minimum height=12mm,
                    fill=white},
  final/.style   = {rectangle, draw, very thick, rounded corners, align=center,
                    inner sep=5pt, minimum width=4.6cm, minimum height=12mm,
                    fill=gray!12},
  excl/.style    = {rectangle, draw, dashed, rounded corners, align=left,
                    inner sep=4pt, minimum width=4.2cm, fill=white,
                    font=\scriptsize},
  arr/.style     = {-{Latex[length=2mm]}, semithick},
]
% --- Universe (spans both columns) ---
\node[top] (s1) {Person--wave observations in panel \\ $N=29{,}388$};

% --- Age 9 track (left column) ---
\node[box,   below left =10mm and 5mm of s1] (a9_1) {Assay wave: age 9 \\ $N=4{,}898$};
\node[box,   below=of a9_1]                  (a9_2) {Non-missing epigenetic clocks \\ $N=1{,}971$};
\node[final, below=of a9_2]                  (a9_3) {\textbf{Estimation sample, age 9} \\ \textbf{$N=1{,}922$}};

% --- Age 15 track (right column) ---
\node[box,   below right=10mm and 5mm of s1] (a15_1) {Assay wave: age 15 \\ $N=4{,}898$};
\node[box,   below=of a15_1]                 (a15_2) {Non-missing epigenetic clocks \\ $N=1{,}974$};
\node[final, below=of a15_2]                 (a15_3) {\textbf{Estimation sample, age 15} \\ \textbf{$N=1{,}910$}};

% --- Exclusion boxes (outer sides) ---
\node[excl, left =of a9_1]  (e9_1)  {Excluded: person-waves \\ outside age 9: $-24{,}490$};
\node[excl, left =of a9_2]  (e9_2)  {Excluded: missing \\ epigenetic-clock outcome: $-2{,}927$};
\node[excl, left =of a9_3]  (e9_3)  {Excluded: missing treatment or \\ identification variables: $-49$};

\node[excl, right=of a15_1] (e15_1) {Excluded: person-waves \\ outside age 15: $-24{,}490$};
\node[excl, right=of a15_2] (e15_2) {Excluded: missing \\ epigenetic-clock outcome: $-2{,}924$};
\node[excl, right=of a15_3] (e15_3) {Excluded: missing treatment or \\ identification variables: $-64$};

% --- Arrows ---
\draw[arr] (s1)    -- (a9_1);
\draw[arr] (s1)    -- (a15_1);
\draw[arr] (a9_1)  -- (a9_2);
\draw[arr] (a9_2)  -- (a9_3);
\draw[arr] (a15_1) -- (a15_2);
\draw[arr] (a15_2) -- (a15_3);

\draw[arr] (a9_1)  -- (e9_1);
\draw[arr] (a9_2)  -- (e9_2);
\draw[arr] (a9_3)  -- (e9_3);
\draw[arr] (a15_1) -- (e15_1);
\draw[arr] (a15_2) -- (e15_2);
\draw[arr] (a15_3) -- (e15_3);
\end{tikzpicture}%
}
\caption{Sample-attrition flow from the FFCWS panel to the regression estimation samples at ages 9 and 15.}
\label{fig:attrition}
\justifying
\footnotesize{Notes: Solid boxes report observations retained after each successive restriction; dashed boxes (left-aligned) count exclusions at that step. Each age track is a separate analysis sample drawn from the same person--wave universe.  Sources: FFCWS; CPS; and Thompson~\cite{thompson2017long}.}

\end{figure}
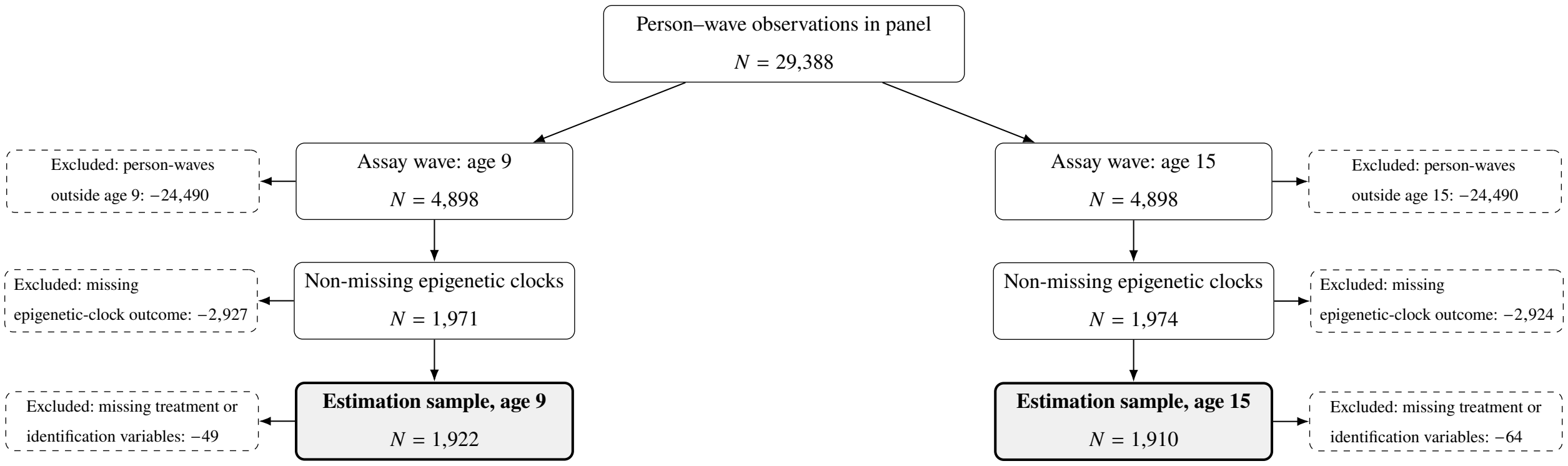

\begin{figure}[H]
    \centering
    \includegraphics[height=0.4\textheight]{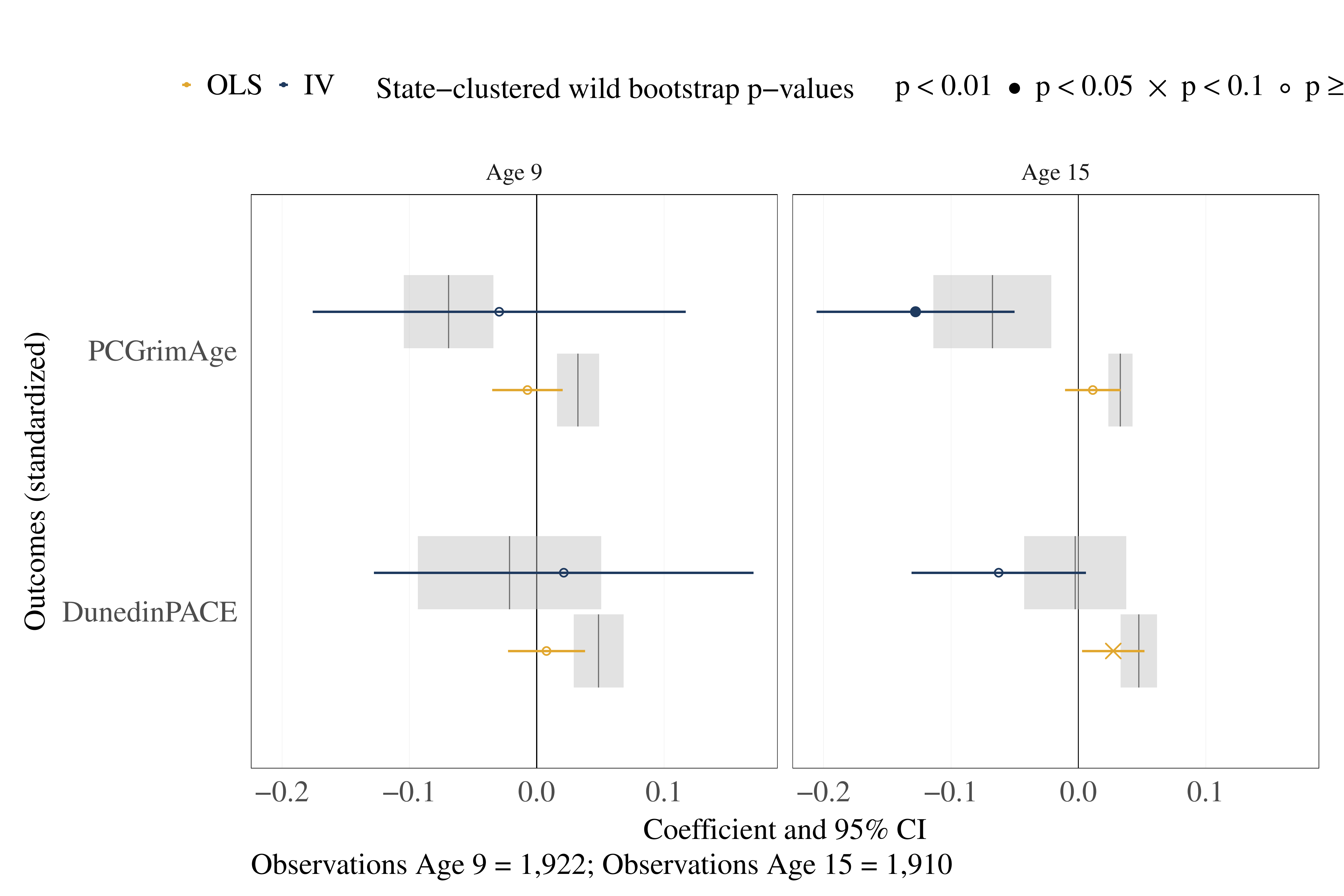}
    \caption{IV estimates excluding cell-type proportion controls.}
    \label{fig:no_cell}
    \justifying
    \footnotesize{
Notes:
Control variables include indicators for the child’s chronological age in months at outcome measurement, year of birth, state of residency, gender, race, methylation processing batch, and an indicator for methylation array platform (Illumina EPIC vs.\ 450K); a continuous age-in-months-by-gender interaction. Cell-type proportion controls are excluded. The baseline estimates and 95\% CIs from Fig.~\ref{fig:secondstage} are shown for reference as shaded grey bands and vertical lines.
Confidence intervals are based on standard errors clustered at the state level.
$p$-values are obtained using a state-clustered wild bootstrap with 1{,}000 replications.
Sources: FFCWS, CPS, and Thompson~\cite{thompson2017long}.
    }
\end{figure}

%%%%%%%%%%%%%%%% SUPPLEMENTARY TABLES %%%%%%%%%%%%%%%

\begin{table}[H]
\centering
{\scriptsize
\setlength{\tabcolsep}{4pt}
\renewcommand{\arraystretch}{0.8}
\begin{tabular}{lcccccccc}
\toprule
 & \multicolumn{4}{c}{Age 9} & \multicolumn{4}{c}{Age 15} \\
\cmidrule(lr){2-5} \cmidrule(lr){6-9}
 & mean & sd & min & max & mean & sd & min & max \\
\midrule
Age & 9.01 & 0.34 & 8.00 & 11.00 & 15.03 & 0.64 & 14.00 & 18.00 \\
Female & 0.49 & 0.50 & 0.00 & 1.00 & 0.49 & 0.50 & 0.00 & 1.00 \\
Race: White & 0.19 & 0.39 & 0.00 & 1.00 & 0.19 & 0.39 & 0.00 & 1.00 \\
Race: Black & 0.46 & 0.50 & 0.00 & 1.00 & 0.47 & 0.50 & 0.00 & 1.00 \\
Race: Hispanic & 0.27 & 0.44 & 0.00 & 1.00 & 0.27 & 0.44 & 0.00 & 1.00 \\
Race: Other & 0.03 & 0.17 & 0.00 & 1.00 & 0.03 & 0.17 & 0.00 & 1.00 \\
Race: Multi-racial & 0.05 & 0.22 & 0.00 & 1.00 & 0.05 & 0.22 & 0.00 & 1.00 \\
Alabama & 0.00 & 0.05 & 0.00 & 1.00 & 0.00 & 0.06 & 0.00 & 1.00 \\
Arizona & 0.00 & 0.05 & 0.00 & 1.00 & 0.00 & 0.06 & 0.00 & 1.00 \\
Arkansas & 0.00 & 0.02 & 0.00 & 1.00 & 0.00 & 0.04 & 0.00 & 1.00 \\
California & 0.12 & 0.33 & 0.00 & 1.00 & 0.12 & 0.33 & 0.00 & 1.00 \\
Colorado & 0.00 & 0.03 & 0.00 & 1.00 & 0.00 & 0.02 & 0.00 & 1.00 \\
Connecticut & 0.00 & 0.05 & 0.00 & 1.00 & 0.00 & 0.05 & 0.00 & 1.00 \\
Delaware & 0.00 & 0.06 & 0.00 & 1.00 & 0.00 & 0.06 & 0.00 & 1.00 \\
Florida & 0.03 & 0.16 & 0.00 & 1.00 & 0.03 & 0.16 & 0.00 & 1.00 \\
Georgia & 0.01 & 0.09 & 0.00 & 1.00 & 0.01 & 0.08 & 0.00 & 1.00 \\
Illinois & 0.03 & 0.16 & 0.00 & 1.00 & 0.03 & 0.17 & 0.00 & 1.00 \\
Indiana & 0.09 & 0.28 & 0.00 & 1.00 & 0.09 & 0.28 & 0.00 & 1.00 \\
Iowa & 0.00 & 0.03 & 0.00 & 1.00 & 0.00 & 0.03 & 0.00 & 1.00 \\
Kentucky & 0.00 & 0.02 & 0.00 & 1.00 & 0.00 & 0.05 & 0.00 & 1.00 \\
Maryland & 0.06 & 0.23 & 0.00 & 1.00 & 0.05 & 0.23 & 0.00 & 1.00 \\
Massachusetts & 0.02 & 0.14 & 0.00 & 1.00 & 0.02 & 0.13 & 0.00 & 1.00 \\
Michigan & 0.08 & 0.27 & 0.00 & 1.00 & 0.09 & 0.28 & 0.00 & 1.00 \\
Minnesota & 0.00 & 0.05 & 0.00 & 1.00 & 0.00 & 0.05 & 0.00 & 1.00 \\
Mississippi & 0.00 & 0.02 & 0.00 & 1.00 & 0.00 & 0.02 & 0.00 & 1.00 \\
Missouri & 0.00 & 0.05 & 0.00 & 1.00 & 0.00 & 0.02 & 0.00 & 1.00 \\
Nebraska & 0.00 & 0.02 & 0.00 & 1.00 & 0.00 & 0.02 & 0.00 & 1.00 \\
Nevada & 0.00 & 0.02 & 0.00 & 1.00 & 0.00 & 0.02 & 0.00 & 1.00 \\
New Hampshire & 0.00 & 0.03 & 0.00 & 1.00 & 0.00 & 0.04 & 0.00 & 1.00 \\
New Jersey & 0.06 & 0.23 & 0.00 & 1.00 & 0.05 & 0.23 & 0.00 & 1.00 \\
New Mexico & 0.00 & 0.02 & 0.00 & 1.00 & 0.00 & 0.02 & 0.00 & 1.00 \\
New York & 0.04 & 0.19 & 0.00 & 1.00 & 0.03 & 0.18 & 0.00 & 1.00 \\
North Carolina & 0.01 & 0.08 & 0.00 & 1.00 & 0.01 & 0.08 & 0.00 & 1.00 \\
Ohio & 0.02 & 0.14 & 0.00 & 1.00 & 0.02 & 0.15 & 0.00 & 1.00 \\
Pennsylvania & 0.08 & 0.27 & 0.00 & 1.00 & 0.08 & 0.27 & 0.00 & 1.00 \\
Rhode Island & 0.00 & 0.04 & 0.00 & 1.00 & 0.00 & 0.05 & 0.00 & 1.00 \\
South Carolina & 0.00 & 0.06 & 0.00 & 1.00 & 0.00 & 0.06 & 0.00 & 1.00 \\
Tennessee & 0.03 & 0.16 & 0.00 & 1.00 & 0.03 & 0.16 & 0.00 & 1.00 \\
Texas & 0.16 & 0.37 & 0.00 & 1.00 & 0.16 & 0.37 & 0.00 & 1.00 \\
Virginia & 0.09 & 0.28 & 0.00 & 1.00 & 0.09 & 0.28 & 0.00 & 1.00 \\
Washington & 0.00 & 0.04 & 0.00 & 1.00 & 0.00 & 0.03 & 0.00 & 1.00 \\
Wisconsin & 0.07 & 0.26 & 0.00 & 1.00 & 0.07 & 0.25 & 0.00 & 1.00 \\
\midrule
Observations & 1,922 & & & & 1,910 & & & \\
\bottomrule
\end{tabular}

}
\caption{Descriptive statistics for the analytic sample.}
\label{tab:desc}
\justifying
\scriptsize
Notes: Variables include the child’s age at outcome measurement (in years), gender, race, and state of residency. The sample is restricted to children with non-missing epigenetic clock measures and non-missing simulated eligibility. Source: FFCWS.
\end{table}

\begin{table}[H]
\centering
{\scriptsize
\setlength{\tabcolsep}{4pt}
\renewcommand{\arraystretch}{0.8}
\begin{tabular}[t]{lcccc}
\toprule
\multicolumn{1}{c}{ } & \multicolumn{2}{c}{Age 9} & \multicolumn{2}{c}{Age 15} \\
\cmidrule(l{3pt}r{3pt}){2-3} \cmidrule(l{3pt}r{3pt}){4-5}
 & OLS & IV & OLS & IV\\
\midrule
 &   &   &   &  \\
Panel A: PCGrimAge & 0.032*** & -0.069*** & 0.033*** & -0.068**\\
 & (0.008) & (0.018) & (0.005) & (0.024)\\
 &   &   &   &  \\
Panel B: DunedinPACE & 0.049*** & -0.021 & 0.047*** & -0.002\\
 & (0.010) & (0.037) & (0.007) & (0.020)\\
 &   &   &   &  \\
\midrule
Observations & 1,922 & 1,922 & 1,910 & 1,910\\
\bottomrule
\end{tabular}

}
\caption{Causal effects of an additional wave of CHIP or Medicaid eligibility on epigenetic aging (OLS and IV estimates)}
\label{tab:second_stage}
\justifying
\scriptsize
Notes:
In OLS specifications, treatment is observed cumulative eligibility for Medicaid/CHIP.
In IV specifications, the endogenous treatment is observed cumulative eligibility, instrumented with simulated eligibility constructed as the cumulative fraction of children eligible for Medicaid/CHIP in a fixed national CPS sample by age, state, and year.
Control variables include indicators for the child's chronological age in months at outcome measurement, year of birth, state of residency, gender, race, methylation processing batch, and an indicator for methylation array platform (Illumina EPIC vs.\ 450K); a continuous age-in-months-by-gender interaction; and continuous measures of DNA-methylation-derived cell-type proportions (epithelial, fibroblast, and immune-cell components).
$p$-values are obtained using a state-clustered wild bootstrap with 1{,}000 replications.
Standard errors clustered at the state level in parentheses. Stars denote statistical significance: $^{*}\,p<0.10$, $^{**}\,p<0.05$, $^{***}\,p<0.01$.
Sources: FFCWS, CPS, and Thompson~\cite{thompson2017long}.
\end{table}

\begin{table}[H]
    \centering
\begin{tabular}{lcc}
\toprule
 & (1) & (2) \\
VARIABLES & Age 9 & Age 15 \\
\midrule
Simulated Eligibility & 1.29*** & 1.23*** \\
 & (0.063) & (0.092) \\
\addlinespace
Observations & 1,922 & 1,910 \\
F stat & 411.7 & 176.8 \\
\bottomrule
\end{tabular}

    \caption{First stage: effect of simulated eligibility on observed cumulative Medicaid/CHIP eligibility.}
    \label{tab:firststage}

    \justifying
    \footnotesize{
Notes:
Outcome is observed cumulative eligibility for Medicaid/CHIP. The instrument is simulated eligibility, constructed as the cumulative fraction of children eligible for Medicaid/CHIP in a fixed national CPS sample by age, state, and year. Control variables include indicators for the child’s chronological age in months at outcome measurement, year of birth, state of residency, gender, and race; a continuous age-in-months-by-gender interaction; DNA-methylation-derived cell-type proportions (epithelial, fibroblast, and immune-cell components); methylation processing batch; and an indicator for methylation array platform (Illumina EPIC vs.\ 450K).
First-stage F-statistics and standard errors are analytic (cluster-robust at the state level); second-stage estimates use state-clustered wild-bootstrap inference. Standard errors in parentheses; $^{*}\,p<0.10$, $^{**}\,p<0.05$, $^{***}\,p<0.01$.
Sources: FFCWS, CPS, and Thompson~\cite{thompson2017long}.
    }
\end{table}

\begin{table}[H]
    \centering
\begin{tabular}{lcc}
\toprule
 & (1) & (2) \\
VARIABLES & Age 9 & Age 15 \\
\midrule
Simulated Eligibility & 1.28*** & 1.21*** \\
 & (0.061) & (0.079) \\
\addlinespace
Observations & 1,922 & 1,910 \\
F stat & 446.5 & 232.8 \\
\bottomrule
\end{tabular}

    \caption{First stage excluding cell-type proportion controls.}
    \label{tab:first_stage_no_cell}

    \justifying
    \footnotesize{
Notes:
Outcome is observed cumulative eligibility for Medicaid/CHIP. The instrument is simulated eligibility, constructed as the cumulative fraction of children eligible for Medicaid/CHIP in a fixed national CPS sample by age, state, and year.
Control variables include indicators for the child’s chronological age in months at outcome measurement, year of birth, state of residency, gender, and race; a continuous age-in-months-by-gender interaction; an indicator for methylation array platform (Illumina EPIC vs.\ 450K); and methylation processing batch.
First-stage F-statistics and standard errors are analytic (cluster-robust at the state level); second-stage estimates use state-clustered wild-bootstrap inference. Standard errors in parentheses; $^{*}\,p<0.10$, $^{**}\,p<0.05$, $^{***}\,p<0.01$.
Sources: FFCWS, CPS, and Thompson~\cite{thompson2017long}.
    }
\end{table}

\begin{table}[H]
\centering
{\scriptsize
\setlength{\tabcolsep}{4pt}
\renewcommand{\arraystretch}{0.8}
	\begin{tabular}{lccc}
		\toprule
		State & Pre-CHIP & Post-CHIP & Total \\
		\midrule
		Alabama & 0 & 4 & 4 \\
		Arizona & 0 & 5 & 5 \\
		Arkansas & 0 & 1 & 1 \\
		California & 9 & 231 & 240 \\
		Colorado & 0 & 2 & 2 \\
		Connecticut & 0 & 4 & 4 \\
		Delaware & 0 & 6 & 6 \\
		Florida & 1 & 48 & 49 \\
		Georgia & 0 & 14 & 14 \\
		Illinois & 0 & 49 & 49 \\
		Indiana & 0 & 168 & 168 \\
		Iowa & 0 & 2 & 2 \\
		Kentucky & 1 & 0 & 1 \\
		Maryland & 0 & 111 & 111 \\
		Massachusetts & 0 & 36 & 36 \\
		Michigan & 0 & 156 & 156 \\
		Minnesota & 0 & 4 & 4 \\
		Mississippi & 0 & 1 & 1 \\
		Missouri & 0 & 4 & 4 \\
		Nebraska & 0 & 1 & 1 \\
		Nevada & 0 & 1 & 1 \\
		New Hampshire & 0 & 2 & 2 \\
		New Jersey & 0 & 111 & 111 \\
		New Mexico & 0 & 1 & 1 \\
		New York & 0 & 69 & 69 \\
		North Carolina & 0 & 11 & 11 \\
		Ohio & 0 & 41 & 41 \\
		Pennsylvania & 1 & 152 & 153 \\
		Rhode Island & 0 & 3 & 3 \\
		South Carolina & 0 & 6 & 6 \\
		Tennessee & 0 & 49 & 49 \\
		Texas & 102 & 202 & 304 \\
		Virginia & 0 & 170 & 170 \\
		Washington & 0 & 3 & 3 \\
		Wisconsin & 1 & 135 & 136 \\
		\midrule
		Total & 115 & 1803 & 1918 \\
		\bottomrule
	\end{tabular}

}
\caption{Number of observations born before and after CHIP implementation, by state.}
\label{tab:pre_post_birth}
\justifying
\scriptsize
Notes: The sample is restricted to individuals with non-missing epigenetic clock measures at age 9 and non-missing simulated eligibility. Source: FFCWS.
\end{table}

\begin{table}[H]
\centering
{\scriptsize
\setlength{\tabcolsep}{4pt}
\renewcommand{\arraystretch}{0.8}
\begin{tabular}{l*{6}{c}}
\toprule
            &        Age0&        Age1&        Age3&        Age5&        Age9&       Age15\\
\midrule
Age0        &           1&    .5493721&     .434378&    .4113307&    .4042209&    .4583207\\
Age1        &    .5493721&           1&     .807116&    .7096097&    .6770266&    .6596448\\
Age3        &     .434378&     .807116&           1&    .9115827&    .8658519&    .8283379\\
Age5        &    .4113307&    .7096097&    .9115827&           1&    .9545409&    .9123692\\
Age9        &    .4042209&    .6770266&    .8658519&    .9545409&           1&    .9813027\\
Age15       &    .4583207&    .6596448&    .8283379&    .9123692&    .9813027&           1\\
\bottomrule
\end{tabular}

}
\caption{Pairwise correlations of simulated eligibility across child ages.}
\label{tab:corr}
\justifying
\scriptsize
Notes: Sample restricted to non-missing observations for epigenetic clocks at age 9 and simulated eligibility.
Sources: FFCWS, CPS, and Thompson~\cite{thompson2017long}.
\end{table}

\footnotesize
\setlength{\tabcolsep}{4pt}
\renewcommand{\arraystretch}{1.1}
\begin{longtable}{@{}p{3.2cm} c l p{3.9cm} p{3.9cm}@{}}
\caption{Construction of mediator variables from FFCWS items}\label{tab:mediator_construction}\\
\textbf{Variable} & \textbf{Wave} & \textbf{Source} & \textbf{Original FFCWS coding} & \textbf{Construction rule} \\
\midrule
\endfirsthead
\multicolumn{5}{@{}l}{\textit{Table \ref{tab:mediator_construction} (continued)}} \\
\toprule
\textbf{Variable} & \textbf{Wave} & \textbf{Source} & \textbf{Original FFCWS coding} & \textbf{Construction rule} \\
\midrule
\endhead
\midrule
\multicolumn{5}{r@{}}{\textit{Continued on next page}} \\
\endfoot
\bottomrule
\multicolumn{5}{@{}p{15cm}@{}}{\footnotesize \textit{Notes.} Missing-code convention: items coded $-1$ (refuse), $-2$ (don't know), $-3$ (missing), $-5$ (not asked), $-6$ (skip), and $-9$ (not in wave) are all set to missing prior to construction by program \texttt{P\_missingvalues}; for BMI z-scores only $-9$ is treated as missing, preserving legitimate negative z-scores. \textsuperscript{a}Mother smoked during pregnancy is measured at the baseline (wave 0). \textit{Source:} FFCWS.} \\
\endlastfoot
\multicolumn{5}{@{}l}{\textit{Panel A: Smoking}} \\
\addlinespace[2pt]
Mother smoked during pregnancy\textsuperscript{a} & 0  & m1g4 & 1: $\geq 1$ pack/day; 2: $<1$ pack/day; 3: $<1$ cigarette/day; 4: did not smoke & $=1$ if m1g4 $\in \{1,2,3\}$; $=0$ if m1g4 $=4$ \\
Any HH member smokes & 9 & p5h15, p5h15a & p5h15: PCG/bio parent smokes (1: yes; 2: no); p5h15a: anyone else in household smokes (1: yes; 2: no) & $=1$ if p5h15 $=1$ or p5h15a $=1$; $=0$ if p5h15 $=2$ and p5h15a $=2$ \\
Any HH member smokes & 15 & p6h76, p6h74, p6h78 & p6h76: PCG smoking past month (0: none; 1: 1--2 days/week; 2: 3--5 days/week; 3: 6--7 days/week); p6h74: PCG ever smoked regularly (1: yes; 2: no); p6h78: count of other smokers in household & $=1$ if p6h76 $\in \{1,2,3\}$ or p6h78 $>0$; $=0$ if (p6h76 $=0$ or p6h74 $=2$) and p6h78 $=0$ \\
Child/youth ever tried smoking & 9 & k5f1l & 1: yes; 2: no (child secretly tried cigarette/tobacco) & $=1$ if k5f1l $=1$; $=0$ if k5f1l $=2$ \\
Child/youth ever tried smoking & 15 & k6d40 & 1: yes; 2: no (youth ever smoked an entire cigarette) & $=1$ if k6d40 $=1$; $=0$ if k6d40 $=2$ \\
\addlinespace[3pt]
\multicolumn{5}{@{}l}{\textit{Panel B: Family relationships}} \\
\addlinespace[2pt]
Saw bio father past year & 9 & k5conf2 & 1: lives w/ mother and child; 2: yes (not same HH); 3: no & $=1$ if k5conf2 $\in \{1,2\}$; $=0$ if k5conf2 $=3$ \\
Saw bio father past year & 15 & k6c21 & 1: yes; 2: no & $=1$ if k6c21 $=1$; $=0$ if k6c21 $=2$ \\
Close to mother & 9 / 15 & k5a2e / k6c17 & 1: extremely close; 2: quite close; 3: fairly close; 4: not very close & $=1$ if source $\in \{1,2\}$; $=0$ if source $\in \{3,4\}$ \\
Close to father & 9 / 15 & k5a3e / k6c28 & same 4-point scale as Close to mother & $=1$ if source $\in \{1,2\}$; $=0$ if source $\in \{3,4\}$ \\
Communicates well w/ mother & 9 / 15 & k5a2f / k6c18 & same 4-point scale (communication quality) & $=1$ if source $\in \{1,2\}$; $=0$ if source $\in \{3,4\}$ \\
Communicates well w/ father & 9 / 15 & k5a3f / k6c29 & same 4-point scale & $=1$ if source $\in \{1,2\}$; $=0$ if source $\in \{3,4\}$ \\
\addlinespace[3pt]
\multicolumn{5}{@{}l}{\textit{Panel C: Health}} \\
\addlinespace[2pt]
BMI z-score & 9 / 15 & hv5\_bmiz / ck6bmiz & continuous CDC age-/sex-standardised BMI z-score; only $-9$ is missing & direct copy when source is non-missing \\
Overweight & 9 / 15 & hv5\_bmiz / ck6bmiz & continuous BMI z-score & $=1$ if z $\geq 1.04$; $=0$ if z $< 1.04$ (CDC $\geq$85th pctile) \\
Obese & 9 / 15 & hv5\_bmiz / ck6bmiz & continuous BMI z-score & $=1$ if z $\geq 1.64$; $=0$ if z $< 1.64$ (CDC $\geq$95th pctile) \\
Health rated good+ & 9 & p5h1 & 1: excellent; 2: very good; 3: good; 4: fair; 5: poor (PCG-reported) & $=1$ if p5h1 $\in \{1,2,3\}$; $=0$ if p5h1 $\in \{4,5\}$ \\
Health rated good+ & 15 & k6d3 & same 5-point scale (youth self-report) & $=1$ if k6d3 $\in \{1,2,3\}$; $=0$ if k6d3 $\in \{4,5\}$ \\
\addlinespace[3pt]
\multicolumn{5}{@{}l}{\textit{Panel D: Physical development}} \\
\addlinespace[2pt]
Has menstruated & 9 & p5h22 & 1: yes (has menstruated); 2: no & $=1$ if p5h22 $=1$; $=0$ if p5h22 $=2$ \\
Has menstruated & 15 & k6d9 & 1: yes; 2: no & $=1$ if k6d9 $=1$; $=0$ if k6d9 $=2$ \\
Early developer vs peers & 9 & p5h23 & 1: much earlier; 2: earlier; 3: about same; 4: later; 5: much later (vs peers) & $=1$ if p5h23 $\in \{1,2\}$; $=0$ if p5h23 $\in \{3,4,5\}$ \\
Early developer vs peers & 15 & k6d8 & 1: earlier; 2: about the same; 3: later & $=1$ if k6d8 $=1$; $=0$ if k6d8 $\in \{2,3\}$ \\
Growth spurt started & 9 & p5h17 & 1: hasn't started; 2--4: progressive Tanner-style stages of growth spurt & $=1$ if p5h17 $\in \{2,3,4\}$; $=0$ if p5h17 $=1$ \\
Pubic/underarm hair & 9 & p5h17a & 1: hasn't started; 2--4: stages of pubic / underarm hair & $=1$ if p5h17a $\in \{2,3,4\}$; $=0$ if p5h17a $=1$ \\
Skin changes/acne & 9 & p5h17b & 1: hasn't started; 2--4: stages of skin change/acne & $=1$ if p5h17b $\in \{2,3,4\}$; $=0$ if p5h17b $=1$ \\
Voice deepening & 9 (boys) & p5h19 & 1: hasn't started; 2--3: stages of voice deepening & $=1$ if p5h19 $\in \{2,3\}$; $=0$ if p5h19 $=1$ \\
Facial hair & 9 (boys) & p5h19a & 1: hasn't started; 2--3: stages of facial hair & $=1$ if p5h19a $\in \{2,3\}$; $=0$ if p5h19a $=1$ \\
Breast development & 9 (girls) & p5h21 & 1: hasn't started; 2--4: stages of breast development & $=1$ if p5h21 $\in \{2,3,4\}$; $=0$ if p5h21 $=1$ \\
Age at menarche (years) & 15 (girls) & k6d10 & continuous age at first menstruation (years) & direct copy of k6d10 \\
\addlinespace[3pt]
\multicolumn{5}{@{}l}{\textit{Panel E: Healthcare utilisation}} \\
\addlinespace[2pt]
Regular doctor check-up & 9 & p5h6 & 1: never; 2: 1--3 times; 3: 4$+$ regular check-ups past year & numRegDoc $=$ recode(1$\to$0, 2$\to$1, 3$\to$2); $=1$ if numRegDoc $\in \{1,2\}$; $=0$ if numRegDoc $=0$ \\
Regular doctor check-up & 15 & p6b24 & 1: yes; 2: no (any regular check-up past year) & $=1$ if p6b24 $=1$; $=0$ if p6b24 $=2$ \\
Healthcare access & 9 & p5h7 & 1: yes; 2: no (has a place for routine care) & $=1$ if p5h7 $=1$; $=0$ if p5h7 $=2$ \\
Healthcare access & 15 & p6b28 & 1: yes; 2: no & $=1$ if p6b28 $=1$; $=0$ if p6b28 $=2$ \\
Takes prescription meds & 9 & p5h3a1 & 1: yes; 2: no (takes doctor-prescribed medication) & $=1$ if p5h3a1 $=1$; $=0$ if p5h3a1 $=2$ \\
Takes prescription meds & 15 & p6b26 & 1: yes; 2: no & $=1$ if p6b26 $=1$; $=0$ if p6b26 $=2$ \\

\end{longtable}

\begin{table}[H]
\centering
{\scriptsize
\setlength{\tabcolsep}{4pt}
\renewcommand{\arraystretch}{0.8}
\begin{tabular}{lccccc}
\toprule
 & Count & Mean & SD & Min & Max \\
\midrule
\multicolumn{6}{l}{\textit{Panel A: Smoking}} \\
Mother smoked during pregnancy & 1919 & 0.19 & 0.39 & 0.00 & 1.00 \\
Any HH member smokes & 1888 & 0.37 & 0.48 & 0.00 & 1.00 \\
Child/youth ever tried smoking & 1907 & 0.01 & 0.10 & 0.00 & 1.00 \\
\multicolumn{6}{l}{\textit{Panel B: Family Relationships}} \\
Saw bio father past year & 1829 & 0.79 & 0.41 & 0.00 & 1.00 \\
Close to mother & 1894 & 0.91 & 0.28 & 0.00 & 1.00 \\
Close to father & 1509 & 0.82 & 0.38 & 0.00 & 1.00 \\
Communicates well w/ mother & 1891 & 0.77 & 0.42 & 0.00 & 1.00 \\
Communicates well w/ father & 1504 & 0.67 & 0.47 & 0.00 & 1.00 \\
\multicolumn{6}{l}{\textit{Panel C: Health}} \\
BMI z-score & 1905 & 0.76 & 1.15 & -7.53 & 2.97 \\
Overweight (BMIz $\geq$ 1.04) & 1905 & 0.42 & 0.49 & 0.00 & 1.00 \\
Obese (BMIz $\geq$ 1.64) & 1905 & 0.26 & 0.44 & 0.00 & 1.00 \\
Health rated good+ & 1921 & 0.97 & 0.17 & 0.00 & 1.00 \\
\multicolumn{6}{l}{\textit{Panel D: Physical Development}} \\
Has menstruated --- girls & 947 & 0.01 & 0.11 & 0.00 & 1.00 \\
Early physical developer vs peers & 1916 & 0.17 & 0.37 & 0.00 & 1.00 \\
Growth spurt started & 1917 & 0.77 & 0.42 & 0.00 & 1.00 \\
Pubic/underarm hair & 1915 & 0.24 & 0.43 & 0.00 & 1.00 \\
Skin changes/acne & 1920 & 0.19 & 0.39 & 0.00 & 1.00 \\
Voice deepening --- boys & 966 & 0.16 & 0.36 & 0.00 & 1.00 \\
Facial hair --- boys & 966 & 0.05 & 0.23 & 0.00 & 1.00 \\
Breast development --- girls & 945 & 0.55 & 0.50 & 0.00 & 1.00 \\
\multicolumn{6}{l}{\textit{Panel E: Healthcare Utilization}} \\
Saw doctor for regular check-up & 1918 & 0.91 & 0.29 & 0.00 & 1.00 \\
Takes prescription medication & 1921 & 0.23 & 0.42 & 0.00 & 1.00 \\
Has healthcare access & 1920 & 0.96 & 0.19 & 0.00 & 1.00 \\
\bottomrule
\end{tabular}

}
\caption{Descriptive statistics of mediator variables: age-9 survey wave.}
\label{tab:desc_controls_9}
\justifying
\scriptsize
Notes: Variables are grouped into five mediator blocks: smoking (maternal prenatal smoking, current household smoking, child’s own smoking), healthcare utilization, family relationships, health, and physical development. Missing values are imputed to the sample mean. Source: FFCWS.
\end{table}

\begin{table}[H]
\centering
{\scriptsize
\setlength{\tabcolsep}{4pt}
\renewcommand{\arraystretch}{0.8}
\begin{tabular}{lccccc}
\toprule
 & Count & Mean & SD & Min & Max \\
\midrule
\multicolumn{6}{l}{\textit{Panel A: Healthcare Utilization}} \\
Saw doctor for regular check-up & 1909 & 0.89 & 0.31 & 0.00 & 1.00 \\
Has healthcare access & 1913 & 0.94 & 0.23 & 0.00 & 1.00 \\
Takes prescription medication & 1914 & 0.30 & 0.46 & 0.00 & 1.00 \\
\multicolumn{6}{l}{\textit{Panel B: Health}} \\
Health rated good+ & 1901 & 0.91 & 0.28 & 0.00 & 1.00 \\
BMI z-score & 1756 & 0.65 & 1.10 & -4.89 & 3.30 \\
Overweight (BMIz $\geq$ 1.04) & 1756 & 0.39 & 0.49 & 0.00 & 1.00 \\
Obese (BMIz $\geq$ 1.64) & 1756 & 0.20 & 0.40 & 0.00 & 1.00 \\
\multicolumn{6}{l}{\textit{Panel C: Physical Development}} \\
Early physical developer vs peers & 1880 & 0.23 & 0.42 & 0.00 & 1.00 \\
Has menstruated --- girls & 949 & 0.98 & 0.15 & 0.00 & 1.00 \\
Age at menarche (years) --- girls & 914 & 11.81 & 1.33 & 8.00 & 15.00 \\
\multicolumn{6}{l}{\textit{Panel D: Family Relationships}} \\
Saw bio father past year & 977 & 0.70 & 0.46 & 0.00 & 1.00 \\
Close to mother & 1883 & 0.85 & 0.36 & 0.00 & 1.00 \\
Communicates well w/ mother & 1762 & 0.75 & 0.43 & 0.00 & 1.00 \\
Close to father & 1607 & 0.57 & 0.50 & 0.00 & 1.00 \\
Communicates well w/ father & 1418 & 0.58 & 0.49 & 0.00 & 1.00 \\
\multicolumn{6}{l}{\textit{Panel E: Smoking}} \\
Mother smoked during pregnancy & 1912 & 0.19 & 0.39 & 0.00 & 1.00 \\
Any HH member smokes & 1914 & 0.36 & 0.48 & 0.00 & 1.00 \\
Child/youth ever tried smoking & 1901 & 0.05 & 0.22 & 0.00 & 1.00 \\
\bottomrule
\end{tabular}

}
\caption{Descriptive statistics of mediator variables: age-15 survey wave.}
\label{tab:desc_controls_15}
\justifying
\scriptsize
Notes: Variables are grouped into five mediator blocks: smoking (maternal prenatal smoking, current household smoking, child’s own smoking), healthcare utilization, family relationships, health, and physical development. Missing values are imputed to the sample mean. Source: FFCWS.
\end{table}

\begin{table}[H]
\centering
{\scriptsize
\setlength{\tabcolsep}{4pt}
\renewcommand{\arraystretch}{0.8}
\begin{tabular}{lcccc}
\toprule
 & \multicolumn{2}{c}{PCGrimAge} & \multicolumn{2}{c}{DunedinPACE} \\
\cmidrule(l{3pt}r{3pt}){2-3} \cmidrule(l{3pt}r{3pt}){4-5}
 & Age 9 & Age 15 & Age 9 & Age 15 \\
\midrule
Mother less than high school & 0.107*** & 0.095*** & 0.115*** & 0.107** \\
 & (0.031) & (0.026) & (0.029) & (0.031) \\
Father less than high school & 0.081*** & 0.056* & 0.152*** & 0.133*** \\
 & (0.026) & (0.028) & (0.028) & (0.027) \\
Household in poverty at birth & 0.050** & 0.071** & 0.055 & 0.085** \\
 & (0.021) & (0.023) & (0.033) & (0.034) \\
Teenage mother at birth & 0.082** & 0.078 & 0.073 & 0.037 \\
 & (0.029) & (0.040) & (0.041) & (0.036) \\
Low birth weight & 0.107** & 0.084* & 0.004 & 0.000 \\
 & (0.042) & (0.041) & (0.048) & (0.049) \\
Maternal smoking during pregnancy & 0.177*** & 0.197*** & -0.013 & 0.070* \\
 & (0.027) & (0.029) & (0.041) & (0.034) \\
Household smoking (current wave) & 0.136*** & 0.125*** & 0.025 & 0.060** \\
 & (0.025) & (0.026) & (0.038) & (0.024) \\
\midrule
\textit{Reference: IV effect of one additional wave of eligibility} & -0.069*** & -0.068** & -0.021 & -0.002 \\
 & (0.018) & (0.024) & (0.037) & (0.020) \\
\bottomrule
\end{tabular}

}
\caption{Benchmarks: associations of early-life conditions with epigenetic aging, compared with the IV effect of eligibility.}
\label{tab:benchmark}
\justifying
\scriptsize
Notes: Each cell is an OLS coefficient from a separate regression of the standardized clock on a binary indicator for the early-life condition, with baseline controls as in Fig.~\ref{fig:secondstage}. The bottom row reproduces the IV estimates from Table~\ref{tab:second_stage}. Standard errors clustered at the state level in parentheses; stars use state-clustered wild-bootstrap $p$-values: $^{*}\,p<0.10$, $^{**}\,p<0.05$, $^{***}\,p<0.01$. Sources: FFCWS, CPS, and Thompson~\cite{thompson2017long}.
\end{table}

\end{document}